%% file: main_letter.tex
\documentclass[aps,prd,twocolumn,superscriptaddress,nofootinbib,floatfix,preprintnumbers]{revtex4-2}
\usepackage[comments,norevision]{omphys}
\revisionnum{1}

\usepackage{booktabs}

\usepackage{hyperref}
\usepackage{orcidlink}

\DeclareMathOperator{\Ran}{Ran}
\DeclareMathOperator{\sech}{sech}

\newcommand{\calA}{\mathcal{A}}
\newcommand{\calT}{\mathcal{T}}
\newcommand{\Ec}{\vsub{E}{c}}            
\newcommand{\omegaEP}{\vsub{\omega}{EP}} 
\newcommand{\psiin}{\vsub{\psi}{in}}     
\newcommand{\psiout}{\vsub{\psi}{out}}   
\newcommand{\psipair}{\vsub{\psi}{pair}} 
\newcommand{\Rpair}{R_{\mathrm{pair},\theta}} 

\input{generated/numbers}

\begin{document}

\preprint{RIKEN-iTHEMS-Report-27}

\title{Stable computation of black-hole ringdown across exceptional points\\ with the Riesz projector}

\author{Okuto Morikawa \orcidlink{0000-0002-0044-4491}}
\email{okuto.morikawa@riken.jp}
\affiliation{Center for Interdisciplinary Theoretical and Mathematical Sciences (iTHEMS), RIKEN, Wako 351-0198, Japan}

\author{Takuya Hirose \orcidlink{0000-0003-0962-8884}}
\email{t.hirose@ip.kyusan-u.ac.jp}
\affiliation{Faculty of Science and Engineering, Kyushu Sangyo University, Fukuoka 813-8503, Japan}

\author{Shoya Ogawa \orcidlink{0000-0003-0900-2486}}
\email{ogawa.shoya.615@m.kyushu-u.ac.jp}
\affiliation{Department of Physics, Kyushu University, 744 Motooka, Nishi-ku, Fukuoka 819-0395, Japan}

\begin{abstract}
Near an exceptional point (EP), two black-hole quasinormal modes (QNMs) become almost
linearly dependent: their contributions to ringdown are large and nearly cancel each other, and
a mode-by-mode calculation becomes numerically unstable. This raises the question of whether
black-hole spectroscopy can be extended from individual QNMs to spectral subspaces. We show
that the contribution of such a pair can be computed stably as a whole with the Riesz projector
of the complex-scaled resolvent, without resolving either mode. At a previously studied avoided
crossing of a $\sech^2$ perturbation of the Regge--Wheeler potential, the half-splitting of the
squared frequencies is $\lvert\Delta\rvert M^2\simeq\excPkkmLitDelta$, where $M$ is the
black-hole mass; at such a splitting, mode-by-mode calculations in double precision have already
lost several digits in our tests, and we trace this instability to a $\lvert\Delta\rvert^{-3}$
amplification of differential errors. The relative error of the pair signal, however, stays at
the level of $\scanPkkmAFloorPsi$ down to $\lvert\Delta\rvert M^2=\scanPkkmAZeroDelta$, the
residual splitting at the EP parameters. For a Gaussian perturbation at its EP, the pair
response to a Gaussian kick agrees with an independent time evolution to order
$\tdYbfRelPairLate$ over $60\le t/M\le100$; neither amplitude nor phase is fitted. We expect
that this construction is applicable to more general black-hole systems with mixed modes.
\end{abstract}
\maketitle

\paragraph*{Introduction.}
How accurately can we predict black-hole ringdown when two quasinormal modes
(QNMs)~\cite{Kokkotas:1999bd,Nollert:1999ji,Berti:2009kk} are so close that roundoff obscures
their splitting? QNM frequencies can be sensitive to small perturbations of the scattering
potential, which is known as spectral instability~\cite{Jaramillo:2020tuu,Cheung:2021bol}, and
two of them can then approach each other at an avoided crossing. As two modes approach an
exceptional point (EP)~\cite{Kato:1995,Heiss:2012dx,Moiseyev:2011}, their residues, that is,
their excitation
factors~\cite{Leaver:1986gd,Sun:1988tz,Andersson:1996cm,Nollert:1998ys,Berti:2006wq,Zhang:2013ksa},
can grow inversely with their frequency
separation~\cite{Yang:2025bhqnmres,PanossoMacedo:2025ep,OuldElHadj:2026princess,Motohashi:2024resonant,Zhou:2026residues}
(see also
Refs.~\cite{Takahashi:2025coupled,Kubota:2026poleskipping,Motohashi:2026polestructure,Rossi:2026kds,Zhao:2026kn,Oshita:2025unstablechords});
their leading contributions cancel, leaving a finite signal. At the EP, a double pole can
produce a damped oscillation with a prefactor linear in
time~\cite{Yang:2025bhqnmres,PanossoMacedo:2025ep,Zhou:2026residues,Destounis:2026ringdownEP,Liu:2026plunge,Zhang:2026rastall}.
Such EPs have been found in various black-hole
systems~\cite{Cavalcante:2024hysteresis,Cavalcante:2026ergodic,Cavalcante:2026knlines,Arcos:2026kn,Destounis:2026knpseudospectra,Xavier:2026kerrsen,Cheng:2026hairyep,Zi:2026halo,Yang:2025bhqnmres,PanossoMacedo:2025ep,OuldElHadj:2026princess,Cao:2026exceptionalline,OuldElHadj:2026isospectrality}
(see also Refs.~\cite{Nakamoto:2026exceptionallines,OuldElHadj:2026regge}).

At an EP, the eigenvalue problem is not diagonalizable: the two eigenfunctions coalesce,
and they are almost linearly dependent near it. A description by individual QNMs, on which
black-hole spectroscopy~\cite{Dreyer:2003bv,Berti:2025hly} is based, then becomes singular,
whereas the contribution of the pair as a whole remains finite. This gives rise to a physical
question: can black-hole spectroscopy be extended from individual QNMs to spectral subspaces?
Black-hole spectroscopy offers a probe of modified gravity and of physics beyond the Standard
Model~\cite{Berti:2025hly}, and black-hole ringdown also contributes to the stochastic
gravitational-wave background from the formation of primordial black
holes~\cite{DeLuca:2025uov,Yuan:2025bdp,Yu:2026vey}. In coupled systems, an avoided crossing can
occur even between the longest-lived modes~\cite{Takahashi:2025coupled}.

Mode by mode, the difficulty appears long before the EP is reached, as for any nearly
defective eigenvalue
problem~\cite{Wilkinson:1965,Golub:1976,Kagstrom:1980,Stewart:1990,Trefethen:2005};
high-precision arithmetic has been used in such
calculations~\cite{Motohashi:2024resonant,OuldElHadj:2026princess}. In terms of the
half-splitting $\lvert\Delta\rvert M^2=\tfrac12\lvert(M\omega_+)^2-(M\omega_-)^2\rvert$ of two
QNM frequencies~$\omega_\pm$ of a black hole of mass~$M$, the waveform for the $\sech^2$ model
in Fig.~2 of Ref.~\cite{PanossoMacedo:2025ep} corresponds to
$\lvert\Delta\rvert M^2\simeq\excPkkmLitDelta$.
In our own tests in double precision,
separately computed modes lose several digits of accuracy
at $\lvert\Delta\rvert M^2 \sim 10^{-3}$, 
and their error reaches the size of the signal at $\lvert\Delta\rvert M^2\sim10^{-5}$.
This instability limits
the computation of amplitudes and waveforms near an EP; inferring two frequencies from
a measured waveform is a separate
problem~\cite{Zhang:2026rastall,Kubota:2025benchmark,Imafuku:2026detectability,Zhang:2026identifying}.

In this Letter, on the basis of the Riesz--Laurent representation of our previous
work~\cite{Morikawa:2026fzn}, we show that the contribution of the pair can be computed
stably without relying on the linear independence of the two modes: complex
scaling turns the pair into an isolated cluster of eigenvalues, whose Riesz projector gives its
contribution as a whole. For Gaussian and $\sech^2$ perturbations of the Regge--Wheeler
potential~\cite{Yang:2025bhqnmres,PanossoMacedo:2025ep}, the relative error of the pair signal
stays at the level of $\scanPkkmAFloorPsi$ down to
$\lvert\Delta\rvert M^2=\scanPkkmAZeroDelta$, the residual splitting at the EP parameters. Then,
we show that the error of separate modal calculations grows as $\lvert\Delta\rvert^{-3}$;
an independent time evolution shows how much of the ringdown the pair
explains.

\paragraph*{Pair signal from contour moments.}
Let us consider the radial master equation of a Schwarzschild black hole of mass $M$ with a source~$S$,
\begin{equation}
  (z-H)\psi=S,\qquad H=-\frac{\rmd^2}{\rmd x^2}+V(x),\qquad z=\omega^2,
  \label{eq:master}
\end{equation}
in the tortoise coordinate $x=r+2M\log(r/2M-1)$, where
$V=\vsub{V}{RW}+\vsub{V}{bump}$ and $\vsub{V}{RW}=(1-2M/r)\,[\ell(\ell+1)/r^2-6M/r^3]$ is the
axial Regge--Wheeler potential for $\ell=2$~\cite{Regge:1957td,Chandrasekhar:1985kt}. The
QNMs are not eigenvalues of~$H$ on $L^2(\bbR)$; we therefore work with the complex-scaled
operator~\cite{Ogawa:2026veu,Ogawa:2026opj,Ogawa:2026cgq} (see also
Refs.~\cite{Morikawa:2025xjq,Morikawa:2025vvs,Morikawa:2026nzp,Morikawa:2025inx}). On the contour
of exterior complex scaling (ECS), $C_\theta=\{\zeta(x)\}$ of Eq.~\eqref{eq:ecs} in the
Supplemental Material (SM)~\cite{SM}%
\nocite{Davies:2003schur,Higham:2008functions,Higham:2010acta,%
  AutoTortoise,Dormand:1980,Leaver:1985ax,%
  Zerilli:1970se,Bezanson:2017}%
, which leaves an
interval $[-\vsub{x}{0L},\vsub{x}{0R}]$ undeformed and rotates the two outer parts by the angle
$\theta$, outgoing solutions become square
integrable~\cite{Aguilar:1971ve,Balslev:1971vb,Simon:1979ecs}, and the QNMs in the uncovered
sector become discrete eigenvalues $E_n=\omega_n^2$ of the scaled operator
$H_\theta=-\rmd^2/\rmd\zeta^2+V(\zeta)$, which is complex symmetric with respect to the
bilinear form $\braket{g|f}=\int_{C_\theta}g(\zeta)f(\zeta)\,\rmd\zeta$. For a source $f$ and
an observer $g$ supported in the unscaled region, where the scaling acts as the identity (or
dilation analytic and continued to~$C_\theta$), the matrix element
$\braket{g|(z-H_\theta)^{-1}|f}$ does not depend on~$\theta$; it is the analytic
continuation of the retarded matrix element $\braket{g|(z-H)^{-1}|f}$ from $\im\omega>0$ to
the QNM sheet. We keep the subscript~$\theta$ on the complex-scaled operators and write
$R_\theta(z)=(z-H_\theta)^{-1}$.

Let $\Gamma$ be a closed contour in the $z$ plane enclosing exactly two eigenvalues $E_\pm$
of~$H_\theta$ and nothing else. The contour moments~\cite{Morikawa:2026fzn}
\begin{equation}
  P_\theta=\frac{1}{2\pi\rmi}\oint_\Gamma R_\theta(z)\,\rmd z,\quad
  M_{1,\theta}=\frac{1}{2\pi\rmi}\oint_\Gamma z\,R_\theta(z)\,\rmd z
  \label{eq:moments}
\end{equation}
with $M_{1,\theta}=H_\theta P_\theta$ define the Riesz projector $P_\theta$ onto the two-dimensional invariant subspace, the spectral center
$\Ec=\tfrac12\Tr M_{1,\theta}$, the traceless part $K_\theta=M_{1,\theta}-\Ec P_\theta$ of the cluster, and the squared
half-splitting $\Delta^2=\tfrac12\Tr K_\theta^2$, with $E_\pm=\Ec\pm\Delta$; $\Ec$, $\Delta^2$, and
the matrix elements of~$P_\theta$ and $K_\theta$ between sources and observers in the unscaled region do not
depend on~$\theta$ (for the related tools of non-Hermitian spectral theory and contour-integral
eigensolvers, see
Refs.~\cite{Kato:1995,Hashimoto:2014ep,Besson:2025keldysh,Linck:2026uniform,Sakurai:2003,Polizzi:2009,Beyn:2012,Binkowski:2024sensitivities}).
By the Cayley--Hamilton theorem on $\Ran P_\theta$, we have $K_\theta^2=\Delta^2P_\theta$. The pair is
at an EP if $\Delta=0$ and $K_\theta\neq0$; then, $K_\theta$ is the eigennilpotent of Ref.~\cite{Kato:1995}.
The pair part of the resolvent is
\begin{equation}
  \Rpair(z)=R_\theta(z)P_\theta=\frac{(z-\Ec)P_\theta+K_\theta}{(z-\Ec)^2-\Delta^2}.
  \label{eq:Rpair}
\end{equation}
We write $p=\braket{g|P_\theta|f}$ and $k=\braket{g|K_\theta|f}$; at the
EP, the matrix element of Eq.~\eqref{eq:Rpair} has a double pole if $k\neq0$. Away from the EP,
the partial fractions
\begin{equation}
  \braket{g|\Rpair(z)|f}=\frac{a_+}{z-E_+}+\frac{a_-}{z-E_-}
  \label{eq:apm}
\end{equation}
with $a_\pm=p/2\pm k/(2\Delta)$ give the usual mode-by-mode amplitudes, which diverge as
$\Delta\to0$, while $a_++a_-=p$ and
$\Delta(a_+-a_-)=k$ stay finite. The quantities $\Ec$, $\Delta^2$, $P_\theta$, and $K_\theta$ are analytic in
the parameters of the potential as long as $\Gamma$ isolates the pair; $\Delta$, $E_\pm$, and
$a_\pm$ are not.

For the initial data $(\psi,\partial_t\psi)|_{t=0}=(0,-f)$, the Fourier--Laplace transform of
the wave equation is Eq.~\eqref{eq:master} with $S=f$, and its retarded solution, continued to
the QNM sheet, is $R_\theta(z)f$ in the unscaled region.
This is the scattered wave $R_\theta(z)V\phi$ of the Lippmann--Schwinger equation for an
incident wave~$\phi$~\cite{Morikawa:2026fzn}, with $f$ in place of~$V\phi$. The contribution of the pair to the signal
observed with~$g$ is then given by
\begin{align}
  \psipair(t)&=-\rmi\sum_\pm\Res_{\omega=\omega_\pm}
  \Bigl[\rme^{-\rmi\omega t}\braket{g|\Rpair(\omega^2)|f}\Bigr]\notag\\
  &=-\rmi\,\frac{1}{2\pi\rmi}\oint_\Gamma h_t(z)\,
  \braket{g|\Rpair(z)|f}\,\rmd z,
  \label{eq:psipair}
\end{align}
where $h_t(z)=\rme^{-\rmi\sqrt{z}\,t}/(2\sqrt{z})$, and $\sqrt{z}$ is the branch continued from
positive real frequency, with $\re\sqrt{z}>0$ and $\im\sqrt{z}<0$ at the pair; it is single
valued inside $\Gamma$, which does not enclose $z=0$. Away from the EP, the first form is the
modal sum $-\rmi[a_+h_t(E_+)+a_-h_t(E_-)]$. The second form is a divided difference of~$h_t$
at~$E_\pm$, which is regular at $\Delta=0$. Numerically, we insert the matrix element of
Eq.~\eqref{eq:Rpair} and sum the integrand over $\nContourStd$ equally spaced nodes on a circle
around~$\Ec$ (the midpoint rule); this needs only $\Ec$, $\Delta^2$, $p$, and $k$, and neither
$E_\pm$ nor a division by~$\Delta$ appears. At coalescence, the residue sum is understood as a single residue at the
double pole; there, the signal reduces to
\begin{align}
  \psipair(t)\vsub{\big|}{EP}&=(D_0+D_1t)\,\rme^{-\rmi\omegaEP t},\notag\\
  D_0&=-\rmi\Bigl(\frac{p}{2\omegaEP}-\frac{k}{4\omegaEP^3}\Bigr),&
  D_1&=-\frac{k}{4\omegaEP^2}.
  \label{eq:D0D1}
\end{align}
Thus, both coefficients are fixed by $p$ and~$k$, and the secular term is present whenever
$k\neq0$. For real $f$ and $g$, the physical field is real; the pair at
$-\omega_\pm^*$ contributes the complex conjugate, so that the pair part of the observed signal
is $2\re\psipair(t)$.

\paragraph*{Models and numerical setup.}
The Gaussian model in Ref.~\cite{Yang:2025bhqnmres} and the
$\sech^2$ model in Ref.~\cite{PanossoMacedo:2025ep} add
\begin{align}
  \vsub{V}{G}(x)&=\varepsilon\exp\Bigl[-\frac{(x-d)^2}{M^2}\Bigr],
  \label{eq:VG}\\
  \vsub{V}{S}(x)&=\frac{\varepsilon}{\cosh^2[(x-a)/\vsub{r}{h}]},\qquad \vsub{r}{h}=2M,
  \label{eq:VS}
\end{align}
respectively, to the Regge--Wheeler potential, where $\varepsilon$ has the dimension
of~$M^{-2}$. In both, two modes close to the fundamental mode of the unperturbed potential
coalesce at a real point of the two-parameter plane (Table~\ref{tab:ep} of the SM). For
the Gaussian model, the EP agrees with the values given in
Refs.~\cite{Yang:2025bhqnmres,Liu:2026plunge} (SM, Sect.~\ref{app:numerics}).
For the $\sech^2$ model, the parameters used for the waveform in Fig.~2 of
Ref.~\cite{PanossoMacedo:2025ep}, $\varepsilon\vsub{r}{h}^2=\pkkmEpsRhLit$ and
$a/\vsub{r}{h}=\pkkmARhLit$, lie on an avoided crossing with
$\lvert\Delta\rvert M^2\simeq\excPkkmLitDelta$; the coalescence occurs at
$\varepsilon\vsub{r}{h}^2=\pkkmEpsRhEPshort$ and $a/\vsub{r}{h}=\pkkmARhEPshort$.

Following Appendix~A of Ref.~\cite{Morikawa:2026fzn}, we discretize the
weak form of Eq.~\eqref{eq:master} on the ECS contour with a finite-element discrete variable
representation (FEDVR)~\cite{Rescigno:2000fedvr}; the discretized operator, again denoted by~$H_\theta$, is a
complex-symmetric band matrix. A quadrature of the moments~\eqref{eq:moments} on a circle around
the pair gives an orthonormal basis~$U$ of $\Ran P_\theta$ and the $2\times2$ matrix $B=U^\dagger H_\theta U$,
from which $\Ec$, $\Delta^2$, $P_\theta$, and~$K_\theta$ follow (SM, Sect.~\ref{app:numerics}); no eigenvector
is formed. The EP itself is a real solution of $\re\Delta^2=\im\Delta^2=0$ in the two-parameter
plane.

\paragraph*{Accuracy through coalescence.}
We approach the EP along straight lines in the parameter space,
$q(s)=\vsub{q}{EP}+s\,\delta q$, so that $\lvert\Delta\rvert\propto s^{1/2}$, as in the
Puiseux expansion at an EP~\cite{Kato:1995}, because $\Delta^2$ is analytic in~$q$ and has a
simple zero at $s=0$; here,
$s\,\delta q$ is a shift of~$d$ or~$a$ by $sM$, or a relative change $s$ of~$\varepsilon$. As
the source and the observer, we take two points in the unscaled region,
$f(x)=\delta(x-\vsub{x}{s})$ and $g(x)=\delta(x-\vsub{x}{o})$ with $\vsub{x}{s}=\xSrc\,M$ and
$\vsub{x}{o}=\xObsYbf\,M$ ($\xObsPkkm\,M$ for the $\sech^2$ model).
In the
discretized problem, $f$ and $g$ are the coefficient vectors of these delta functions in the
FEDVR basis, and the bilinear form is $\braket{g|f}=g^{\mathsf{T}}f$. For each $s$, the pair
signal is computed in double precision and compared with a reference, $\vsup{\psipair}{ref}(t)$, which is the same signal
obtained from the contour moments on the same mesh in $\bitsRef$-bit arithmetic.
Discretization errors do not enter this comparison, and the quadrature error of the contour is
negligible (Table~\ref{tab:budget} of the SM). We use the
relative error of the pair signal,
\begin{equation}
  \epsilon_\psi=\frac{\max_t\lvert\psipair(t)-\vsup{\psipair}{ref}(t)\rvert}
  {\max_t\lvert\vsup{\psipair}{ref}(t)\rvert},
  \qquad 0\le t\le\tmaxRing\,M,
  \label{eq:errmeasure}
\end{equation}
and plot it against the half-splitting $\lvert\Delta\rvert$ of the reference.

From the same matrix, we evaluate the pair signal in the following three ways:
\begin{enumerate}
\item \textit{Riesz contour moments}: the signal is obtained from $\Ec$, $\Delta^2$, $p$, and
  $k$ with the divided difference~\eqref{eq:psipair}.
\item \textit{Modal sum in the same subspace} ($2\times2$ eigensplit): $\Ran P_\theta$ is
  split into two modes by the eigenvectors $y_\pm$ of the $2\times2$ matrix $B$; each lifted
  vector $v_\pm=Uy_\pm$ is normalized with the bilinear form,
  $a_\pm=\braket{g|v_\pm}\braket{v_\pm|f}/\braket{v_\pm|v_\pm}$, and the two modal terms
  $-\rmi a_\pm h_t(E_\pm)$ are added.
\item \textit{Modes computed separately}: the two modes are obtained one at a time by Rayleigh
  quotient iteration (RQI), and their modal terms are added (SM, Sect.~\ref{app:numerics}).
\end{enumerate}
In exact arithmetic, the three calculations give the same signal; they differ only in how
rounding errors enter.

\begin{figure}[tbp]
  \centering
  \includegraphics{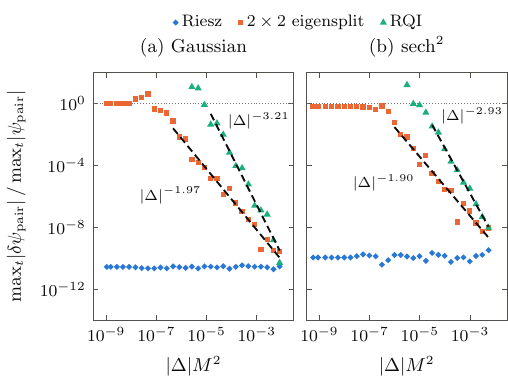}
  \caption{Relative error~\eqref{eq:errmeasure} of the pair signal in double precision
  against the half-splitting $\lvert\Delta\rvert$ of the reference: (a)~Gaussian model
  along~$d$ and (b)~$\sech^2$ model along~$a$. Dashed lines: power-law fits; dotted line: an
  error equal to the signal (the points of RQI continue above the frame). Below
  $\lvert\Delta\rvert M^2\sim10^{-7}$, the error of the eigensplit saturates, because rounding
  errors split the EP by this amount (SM, Sect.~\ref{app:error}).}
  \label{fig:scan}
\end{figure}

Figure~\ref{fig:scan} shows the result. The error of the Riesz construction is flat, at
$\scanYbfDFloorPsi$ for the Gaussian model and $\scanPkkmAFloorPsi$ for the $\sech^2$ model
(medians over the scans), from $\lvert\Delta\rvert M^2=\scanYbfDMaxDelta$ down to
$\scanYbfDMinDelta$, the smallest splitting of the reference sampled on each path; the
higher level for the $\sech^2$ model is consistent with the larger $\lVert P_\theta\rVert_2$ of its
grid (Table~\ref{tab:ep}). It remains so pointwise at late times: at $t=\tmaxRing\,M$, where the
signal has decayed to $\scanYbfDLateDecay$ of its maximum, the pointwise relative error is
$\scanYbfDLateRiesz$. The error of the eigensplit, on the other hand, grows as
$\lvert\Delta\rvert^{-2}$ [fitted exponents $\scanYbfDSlopeSplitUnc$ and
$\scanPkkmASlopeSplitUnc$ in panels~(a) and~(b)] and reaches the size of the signal at
$\lvert\Delta\rvert M^2\simeq\scanYbfDFailSplit$ for the Gaussian model. At the
double-precision parameters of the EP ($s=0$), where the reference has
$\lvert\Delta\rvert M^2=\scanYbfDZeroDelta$ ($\scanPkkmAZeroDelta$ for the $\sech^2$ model), the
errors of the Riesz construction and of the eigensplit are $\scanYbfDZeroRiesz$ and
$\scanYbfDZeroSplit$ for the Gaussian model, and $\scanPkkmAZeroRiesz$ and
$\scanPkkmAZeroSplit$ for the $\sech^2$ model.
There, roundoff masks the splitting itself: for the $\sech^2$ model, the Riesz contour
moments in double precision give $\lvert\Delta\rvert M^2=\condPkkmDeltaFloorObs$
(SM, Sect.~\ref{app:error}), almost $500$ times the reference value. The pair signal, however,
keeps its accuracy.

The three behaviors in Fig.~\ref{fig:scan}, a flat error and the growth as
$\lvert\Delta\rvert^{-2}$ and as $\lvert\Delta\rvert^{-3}$, have different origins.

First, the error of the Riesz construction is flat because the pair part of the resolvent
on~$\Gamma$ is regular at the EP: for a perturbation $\delta H$ of~$H_\theta$ on a fixed
contour, the change of the pair signal is bounded by $\lVert\delta H\rVert$ times a factor that
contains no inverse power of~$\Delta$ [Eq.~\eqref{eq:rieszbound} of the SM].

Secondly, the $\lvert\Delta\rvert^{-2}$ growth of the eigensplit is due to the normalization
of the two eigenvectors, and not to the splitting into two modes as such. The bilinear norms
$\braket{v_\pm|v_\pm}$ are $O(\Delta)$, because the eigenvector becomes self-orthogonal at the
EP, whereas they are computed with an absolute error of the order of the unit roundoff~$u$.
Each amplitude $a_\pm=O(k/\Delta)$ thus carries a relative error $O(u/\lvert\Delta\rvert)$, and
the error of the sum is $O(u\lvert k\rvert\lvert\Delta\rvert^{-2})$; this is a scaling
argument, and we have not verified its coefficient. If the two residues are instead obtained
together from one linear system, with the same eigenvectors, these norms do not appear, and the
modal sum stays accurate in double precision in our scans (SM, Sect.~\ref{app:modal}).

Thirdly, the $\lvert\Delta\rvert^{-3}$ growth appears if each mode is computed on its own.
Suppose that the computed mode~$\pm$, that is, its pole and its residue, is the exact mode of a
slightly different operator $H_\theta+\delta H_\pm$ with $\lVert\delta H_\pm\rVert=O(\eta)$.
Then, to first order in $\delta H_\pm$ (SM, Sect.~\ref{app:error}),
\begin{align}
  \delta\psipair(t)
  &=-\frac{\rmi k\,(c_--c_+)}{4\Delta^3}\,h_t(\Ec)
  +O\Bigl(\frac{\eta}{\lvert\Delta\rvert}\Bigr),\notag\\
  c_\pm&=\Tr(K_\theta\,\delta H_\pm),
  \label{eq:law3}
\end{align}
for $\lvert c_\pm\rvert\ll\lvert\Delta\rvert^2$. Thus, the difference of the two perturbations,
projected with~$K_\theta$, is amplified by $\Delta^{-3}$, whereas a perturbation common to the
two modes is not amplified.
RQI per mode
(Fig.~\ref{fig:scan}) and the excitation factors obtained from the zeros of the Wronskian
(Fig.~\ref{fig:scanfull} of the SM) follow this law, with fitted exponents
$\scanYbfDSlopeRQIUnc$ and $\scanYbfDSlopeJostUnc$ for the Gaussian model; their errors reach
the size of the signal already at $\lvert\Delta\rvert M^2\simeq\scanYbfDFailRQI$ and
$\scanYbfDFailJost$, respectively.

High-precision arithmetic, as used in
Refs.~\cite{Motohashi:2024resonant,OuldElHadj:2026princess}, keeps mode-by-mode results
accurate (SM, Sect.~\ref{app:numerics}). Note that our statements on mode-by-mode computations concern conditioning,
not the correctness of published results.

\paragraph*{What the pair explains in the time domain.}
The error studied above is the numerical error of the pair signal. We now ask a different
question: how much of the actual time evolution does the pair signal explain? As initial data, we take a Gaussian kick,
$(\Psi,\partial_t\Psi)|_{t=0}=(0,-f)$ with $f(x)=M^{-1}\rme^{-(x-\vsub{x}{s})^2/2M^2}$,
observed at~$\vsub{x}{o}$ with the same $g$ as above; times are given in units of~$M$.
For the Riesz construction, $f$ is continued to the contour (its size in the scaled
region is below $10^{-17}$).

\begin{figure}[tbp]
  \centering
  \includegraphics{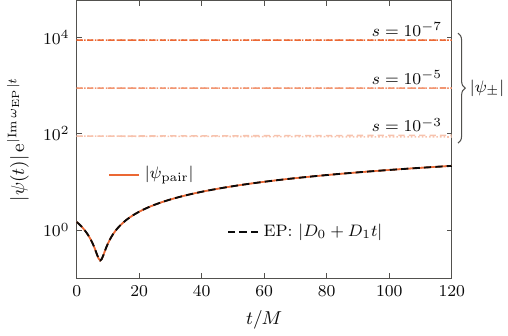}
  \caption{Modal terms $\psi_\pm=-\rmi a_\pm h_t(E_\pm)$ and their sum~$\psipair$ in the
  Gaussian model~\eqref{eq:VG} for the Gaussian kick, multiplied by
  $\rme^{\lvert\im\omegaEP\rvert t}$, at three shifts~$sM$ of the bump from its position at the
  EP. The direct calculation of~$\psipair$ indeed agrees with
  $\lvert D_0+D_1t\rvert$ of Eq.~\eqref{eq:D0D1} (dashed line).}
  \label{fig:ringdown}
\end{figure}

In Fig.~\ref{fig:ringdown}, the two modal terms grow as
$\lvert\Delta\rvert^{-1}$ toward the EP, up to $\ringLetterRatioC$ times their sum at
$\lvert\Delta\rvert M^2=\ringLetterDeltaC$, whereas the sum differs from the secular
form~\eqref{eq:D0D1} at the EP by at most $\ringLetterPairSpread$ of its maximum.

For the comparison, we evolve the same initial data with the \textit{unscaled} operator~$H$ of
Eq.~\eqref{eq:master} on a finite real interval with Dirichlet walls, discretized with the same
kind of FEDVR basis; the matrix is then real symmetric and positive, and
$\Psi(t)=-H^{-1/2}\sin\bigl(H^{1/2}t\bigr)f$ is obtained in closed form from its
eigendecomposition, that is, without time stepping. It contains the prompt response, all modes,
and the tail, whereas the Riesz construction gives the pair alone. The first echo of the walls
reaches the observer after the times that we use. Neither an amplitude nor a phase is fitted in the comparison below.

\begin{figure*}[tbp]
  \centering
  \includegraphics{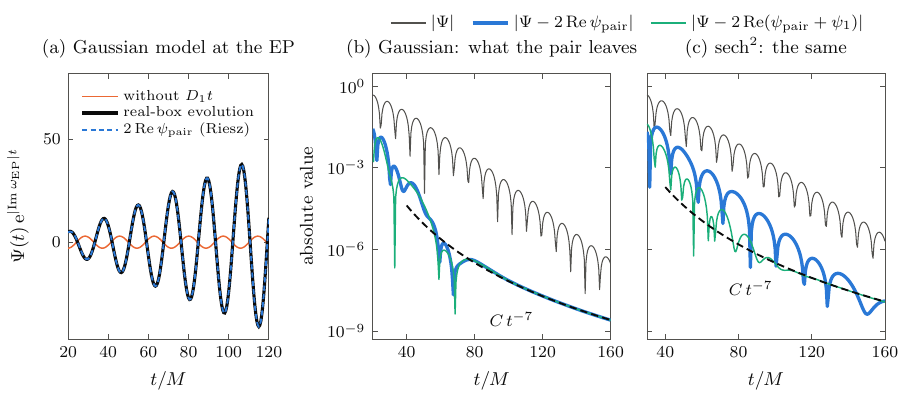}
  \caption{Time evolution on the real axis for the Gaussian kick and the Riesz pair signal
  at the EP; only the tail coefficient~$C$ is fitted. (a)~Gaussian model: the field
  at~$\vsub{x}{o}$ with the decay removed, $2\re\psipair$ of Eq.~\eqref{eq:D0D1}, and the same
  without~$D_1t$. (b)~Gaussian model after the wave has reached the observer: $\lvert\Psi\rvert$ (thin gray),
  the residuals after subtracting the pair (thick blue) and also the next mode~$\psi_1$
  (thin green), and the tail $C(t/M)^{-7}$ (dashed). (c)~The same for the $\sech^2$ model.}
  \label{fig:timedomain}
\end{figure*}

After the prompt response, the field observed at~$\vsub{x}{o}$ consists of the pair signal
$2\re\psipair(t)$, the simple-pole terms of the other modes, whose sum is to be read as an
asymptotic expansion~\cite{Nollert:1998ys}, and the tail from the branch cut.
Figure~\ref{fig:timedomain}(a) shows $\Psi$ for the Gaussian model at the EP, with the
exponential decay removed, together with $2\re[(D_0+D_1t)\rme^{-\rmi\omegaEP t}]$ for the
coefficients~\eqref{eq:D0D1num}. The envelope grows linearly in time, and the two curves agree
on the scale of the figure: the residual
$\max\lvert\Psi-2\re\psipair\rvert/\max\lvert\Psi\rvert$ is $\tdYbfRelPairEarly$ for
$30\le t/M\le60$ and $\tdYbfRelPairLate$ for $60\le t/M\le100$. If the secular term $D_1t$ is
dropped with $D_0$ unchanged, the residual is of the size of the signal itself in both windows.
Even if a single damped oscillation $\re(A\rme^{-\rmi\omegaEP t})$ with a free complex
amplitude~$A$ is fitted to $\Psi$ in the later window by least squares, the residual is
$\tdYbfRelRefitLate$. The agreement of the pair signal is the same on either side of the EP, at
$s=\pm10^{-2}$.

Figure~\ref{fig:timedomain}(b) shows the remainder $\Psi-2\re\psipair$ for the Gaussian model.
At early times, it
is the next mode, $\omega_1M=\tdYbfNextMode$ (Table~\ref{tab:ep}), whose frequency and residue
we take from a dense eigendecomposition of the ECS matrix; subtracting it lowers the residual in
the later window to $\tdYbfRelPairOneLate$. From $t\simeq80M$ on, the remainder is the power-law
tail $C(t/M)^{-7}$, expected for $\ell=2$ and initial data without a static
part~\cite{Price:1972pw,Ching:1995tj}, with $C=\tdYbfTailC$. In this model, the next mode is
damped more than twice as fast as the pair, so that the pair with its secular term dominates
the signal until the tail takes over.

For the $\sech^2$ model [Fig.~\ref{fig:timedomain}(c)], the residual of the pair alone is
$\tdPkkmRelPairLate$ over $60\le t/M\le100$, although the pair signal itself is computed as
accurately as in the Gaussian model. This is due to a neighboring mode,
$\omega_1M=\tdPkkmNextMode$, which is damped only slightly faster than the pair
(Table~\ref{tab:ep}); including this single mode reduces the residual to
$\tdPkkmRelPairOneLate$. Again, the secular term is necessary; without it, the residual is of
the size of the signal, and it is $\tdPkkmRelRefitLate$ for a fitted single damped oscillation.
These statements hold for the initial data, the observation points, and
the time windows considered here.

The same pair data, weighted with Jost solutions inside the contour integral, give further
response quantities that are regular through the EP: the finite combinations of the excitation
factors, the waveform at null infinity, and the pair part of the transmission amplitude
(SM, Sect.~\ref{app:response}).

\paragraph*{Conclusions.}
In this Letter, we showed that the contribution of a pair of black-hole QNMs to ringdown
can be computed stably from an avoided crossing to the EP itself. The calculation uses complex
scaling and the Riesz projector of the pair: no mode is resolved, tracked, or fitted. Even where
roundoff masks the splitting itself, the pair signal keeps its accuracy, because the resolvent
remains regular on a fixed contour around the pair; the same formula holds at the EP, where it
fixes $D_0$ and~$D_1$.

A mode-by-mode calculation, on the other hand, is numerically unstable: its leading error
grows as $\lvert\Delta\rvert^{-3}$ with the difference between the effective perturbations of
the operator for the two modes, and vanishes when they coincide; in our scans, the accuracy is
also kept if the two residues are computed together in the same invariant subspace. How much of
the full ringdown the pair explains depends on the source and on the other modes.

These results suggest that, near an EP, the object to be computed is not an individual
QNM but the spectral subspace of the cluster. Black-hole spectroscopy can then draw on a
prediction for the response of an isolated pair: the spectral center~$\Ec$ and the squared
half-splitting~$\Delta^2$ are common to all sources and observers, and the matrix elements $p$
and~$k$ specify how the source excites the pair and how the observer detects it. It is
interesting to apply our construction to Kerr modes~\cite{Ogawa:2026cgq} and to more general
black-hole systems with mixed modes, and to study how these quantities can be estimated from
observed signals~\cite{Imafuku:2026detectability,Zhang:2026identifying}; this is a future
problem. Since the construction uses only an isolated cluster of
eigenvalues of a non-self-adjoint operator, we also expect that the Riesz projector, a standard
notion of operator theory~\cite{Kato:1995}, can provide a strong
advantage not only as a mathematical concept but also in numerical experiments on similar
problems
on physical responses
even when the conventional eigenmode description breaks down.

\paragraph*{Acknowledgments.}
This work was partially supported by Japan Society for the Promotion of Science (JSPS) Grant-in-Aid for Scientific Research Grant Number JP25K17402 (O.M.).
This work was supported in part by the COREnet project of RCNP, The University of Osaka (No.\ COREnet065 [O.M.\ and S.O.]).
O.M.\ acknowledges the RIKEN Special Postdoctoral Researcher Program and RIKEN FY2025 Incentive Research Projects.

The numerical code and a draft of this manuscript were prepared with the assistance of the
AI system Claude (Anthropic), including its coding agent Claude Code; the authors checked
all results and take full responsibility for the content.

\paragraph*{Data availability.}
The code and the numerical data of this Letter are shared among the authors and are not
publicly available at present. The code is described in Sect.~\ref{app:numerics} of the
SM~\cite{SM}.

\bibliographystyle{apsrev4-2}
\bibliography{ref_letter}

\input{supplement}

\end{document}

%% file: generated/numbers.tex
\newcommand{\thetaStd}{\ensuremath{40^\circ}}
\newcommand{\orderStd}{\ensuremath{11}}
\newcommand{\hCoreStd}{\ensuremath{1}}
\newcommand{\LboxStd}{\ensuremath{300}}
\newcommand{\onsetYbf}{\ensuremath{[-5,\,20]}}
\newcommand{\onsetPkkm}{\ensuremath{[-5,\,30]}}
\newcommand{\xSrc}{\ensuremath{4}}
\newcommand{\xObsYbf}{\ensuremath{18}}
\newcommand{\xObsPkkm}{\ensuremath{28}}
\newcommand{\rhoStd}{\ensuremath{0.03}}
\newcommand{\nContourStd}{\ensuremath{64}}
\newcommand{\bitsRef}{\ensuremath{128}}
\newcommand{\bitsEP}{\ensuremath{192}}
\newcommand{\tmaxRing}{\ensuremath{120}}

\newcommand{\valSchwRW}{\ensuremath{2\times10^{-13}}}
\newcommand{\valTortoise}{\ensuremath{3\times10^{-14}}}

\newcommand{\ybfEpsEP}{\ensuremath{5.082941442078878150\times10^{-3}}}
\newcommand{\ybfEpsEPshort}{\ensuremath{5.08294144208\times10^{-3}}}
\newcommand{\ybfDEP}{\ensuremath{14.311292312764953546}}
\newcommand{\ybfDEPshort}{\ensuremath{14.3112923128}}
\newcommand{\ybfOmegaEPshort}{\ensuremath{0.365368722173 - 0.117440600076\,\rmi}}
\newcommand{\ybfOmegaUnc}{\ensuremath{10^{-20}}}
\newcommand{\ybfEpsDblErr}{\ensuremath{2\times10^{-11}}}
\newcommand{\ybfEpsLit}{\ensuremath{10^{-2.294}}}
\newcommand{\ybfDYLit}{\ensuremath{15.698}}

\newcommand{\pkkmEpsEP}{\ensuremath{5.1186375445608641031\times10^{-4}}}
\newcommand{\pkkmEpsEPshort}{\ensuremath{5.11863754456\times10^{-4}}}
\newcommand{\pkkmAEP}{\ensuremath{23.142197955708273940}}
\newcommand{\pkkmAEPshort}{\ensuremath{23.1421979557}}
\newcommand{\pkkmOmegaEPshort}{\ensuremath{0.368904148961 - 0.107188123612\,\rmi}}
\newcommand{\pkkmEpsRhEPshort}{\ensuremath{2.04745501782\times10^{-3}}}
\newcommand{\pkkmARhEPshort}{\ensuremath{11.5710989779}}
\newcommand{\pkkmOmegaUnc}{\ensuremath{2\times10^{-21}}}
\newcommand{\pkkmEpsDblErr}{\ensuremath{3\times10^{-10}}}
\newcommand{\pkkmEpsRhLit}{\ensuremath{0.00204}}
\newcommand{\pkkmARhLit}{\ensuremath{11.5722}}

\newcommand{\ybfDzeroGauss}{\ensuremath{-0.810691690747569 - 1.218631245103341\,\rmi}}
\newcommand{\ybfDoneGauss}{\ensuremath{0.0796586626428761 + 0.1743654353719961\,\rmi}}
\newcommand{\ybfDzeroVarDbl}{\ensuremath{2\times10^{-10}}}

\newcommand{\ybfBudgetEcMax}{\ensuremath{3\times10^{-20}}}
\newcommand{\ybfBudgetEcOrderNine}{\ensuremath{5\times10^{-16}}}
\newcommand{\ybfBudgetEcNodesThirtyTwo}{\ensuremath{4\times10^{-17}}}

\newcommand{\scanYbfDSlopeRieszUnc}{\ensuremath{+0.007(6)}}
\newcommand{\scanYbfDSlopeSplitUnc}{\ensuremath{-1.97(7)}}
\newcommand{\scanYbfDSlopeRQIUnc}{\ensuremath{-3.2(2)}}
\newcommand{\scanYbfDSlopeJostUnc}{\ensuremath{-2.97(9)}}
\newcommand{\scanYbfDFloorPsi}{\ensuremath{3\times10^{-11}}}
\newcommand{\scanYbfDMinDelta}{\ensuremath{10^{-9}}}
\newcommand{\scanYbfDMaxDelta}{\ensuremath{8\times10^{-3}}}
\newcommand{\scanYbfDJostEc}{\ensuremath{10^{-14}}}
\newcommand{\scanYbfDJostP}{\ensuremath{2\times10^{-13}}}
\newcommand{\scanYbfDFailSplit}{\ensuremath{5\times10^{-8}}}
\newcommand{\scanYbfDFailRQI}{\ensuremath{5\times10^{-6}}}
\newcommand{\scanYbfDFailJost}{\ensuremath{10^{-6}}}
\newcommand{\scanYbfDLateRiesz}{\ensuremath{10^{-10}}}
\newcommand{\scanYbfDLateDecay}{\ensuremath{10^{-5}}}
\newcommand{\scanYbfESlopeRieszUnc}{\ensuremath{0.00(1)}}
\newcommand{\scanYbfESlopeSplitUnc}{\ensuremath{-1.86(7)}}
\newcommand{\scanYbfESlopeRQIUnc}{\ensuremath{-3.02(8)}}
\newcommand{\scanYbfESlopeJostUnc}{\ensuremath{-3.08(7)}}
\newcommand{\scanPkkmASlopeRieszUnc}{\ensuremath{+0.01(2)}}
\newcommand{\scanPkkmASlopeSplitUnc}{\ensuremath{-1.9(1)}}
\newcommand{\scanPkkmASlopeRQIUnc}{\ensuremath{-2.93(7)}}
\newcommand{\scanPkkmASlopeJostUnc}{\ensuremath{-3.00(8)}}
\newcommand{\scanPkkmAFloorPsi}{\ensuremath{10^{-10}}}
\newcommand{\scanPkkmAJostEc}{\ensuremath{7\times10^{-14}}}
\newcommand{\scanPkkmAJostP}{\ensuremath{2\times10^{-12}}}

\newcommand{\scanYbfDZeroDelta}{\ensuremath{3.1\times10^{-10}}}
\newcommand{\scanYbfDZeroRiesz}{\ensuremath{2.9\times10^{-11}}}
\newcommand{\scanYbfDZeroSplit}{\ensuremath{1.0}}
\newcommand{\scanYbfDZeroDual}{\ensuremath{2.5\times10^{-10}}}
\newcommand{\scanPkkmAZeroDelta}{\ensuremath{5.6\times10^{-10}}}
\newcommand{\scanPkkmAZeroRiesz}{\ensuremath{1.2\times10^{-10}}}
\newcommand{\scanPkkmAZeroSplit}{\ensuremath{0.64}}
\newcommand{\scanPkkmAZeroDual}{\ensuremath{1.1\times10^{-10}}}

\newcommand{\scanYbfDDualOnset}{\ensuremath{5\times10^{-7}}}
\newcommand{\scanYbfDDualOverRieszZero}{\ensuremath{9}}

\newcommand{\bitsYbfSplitPerDecade}{\ensuremath{6.7}}
\newcommand{\bitsYbfRQIPerDecade}{\ensuremath{10.2}}
\newcommand{\bitsPkkmSplitPerDecade}{\ensuremath{6.6}}
\newcommand{\bitsPkkmRQIPerDecade}{\ensuremath{9.7}}

\newcommand{\ybfTransPairJost}{\ensuremath{6\times10^{-12}}}
\newcommand{\ybfTransPairSpread}{\ensuremath{10^{-12}}}
\newcommand{\ybfTransPairAtRes}{\ensuremath{0.8529}}
\newcommand{\ybfTransPairPointwiseStd}{\ensuremath{0.57}}
\newcommand{\ybfTransPairPointwiseAlt}{\ensuremath{8.4}}
\newcommand{\ybfTransJost}{\ensuremath{10^{-12}}}

\newcommand{\ringLetterDeltaC}{\ensuremath{8.2\times10^{-6}}}
\newcommand{\ringLetterRatioC}{\ensuremath{3.7\times10^{3}}}
\newcommand{\ringLetterPairSpread}{\ensuremath{5\times10^{-4}}}

\newcommand{\tdYbfRelPairEarly}{\ensuremath{5\times10^{-3}}}
\newcommand{\tdYbfRelPairLate}{\ensuremath{10^{-4}}}
\newcommand{\tdYbfRelRefitLate}{\ensuremath{0.047}}
\newcommand{\tdYbfRelPairOneLate}{\ensuremath{7\times10^{-5}}}
\newcommand{\tdYbfTailC}{\ensuremath{6.8\times10^{6}}}
\newcommand{\tdYbfBoxConv}{\ensuremath{2\times10^{-11}}}
\newcommand{\tdYbfNextMode}{\ensuremath{0.5289 - 0.2502\,\rmi}}
\newcommand{\tdYbfHorizon}{\ensuremath{204}}
\newcommand{\tdPkkmRelPairLate}{\ensuremath{0.02}}
\newcommand{\tdPkkmRelRefitLate}{\ensuremath{0.062}}
\newcommand{\tdPkkmRelPairOneLate}{\ensuremath{4\times10^{-3}}}
\newcommand{\tdPkkmNextMode}{\ensuremath{0.2166 - 0.1255\,\rmi}}
\newcommand{\tdPkkmHorizon}{\ensuremath{214}}

\newcommand{\excYbfSpread}{\ensuremath{5\times10^{-14}}}
\newcommand{\excYbfJost}{\ensuremath{10^{-12}}}
\newcommand{\excYbfFarSpread}{\ensuremath{2\times10^{-14}}}
\newcommand{\excYbfXfar}{\ensuremath{60}}
\newcommand{\excYbfFarRelLate}{\ensuremath{10^{-3}}}
\newcommand{\excYbfLitDelta}{\ensuremath{5.6\times10^{-4}}}
\newcommand{\excYbfLitBPlus}{\ensuremath{4.1170 + 5.2025\,\rmi}}
\newcommand{\excYbfLitBMinus}{\ensuremath{-4.0570 - 5.2706\,\rmi}}
\newcommand{\excPkkmSpread}{\ensuremath{4\times10^{-13}}}
\newcommand{\excPkkmJost}{\ensuremath{7\times10^{-12}}}
\newcommand{\excPkkmFarSpread}{\ensuremath{4\times10^{-14}}}
\newcommand{\excPkkmXfar}{\ensuremath{80}}
\newcommand{\excPkkmFarRelLate}{\ensuremath{7\times10^{-3}}}
\newcommand{\excPkkmLitDelta}{\ensuremath{1.2\times10^{-3}}}
\newcommand{\excPkkmLitBPlus}{\ensuremath{1.5521 + 0.9163\,\rmi}}
\newcommand{\excPkkmLitBMinus}{\ensuremath{-1.4857 - 0.9466\,\rmi}}
\newcommand{\excSchwBzero}{\ensuremath{0.1269023675 + 0.0203151045\,\rmi}}
\newcommand{\excSchwBzeroLitDiff}{\ensuremath{4\times10^{-7}}}

\newcommand{\condYbfNormPtwo}{\ensuremath{168.8}}
\newcommand{\condYbfDeltaFloorBound}{\ensuremath{5.3\times10^{-7}}}
\newcommand{\condYbfDeltaFloorObs}{\ensuremath{8.7\times10^{-8}}}
\newcommand{\condYbfDeltaRoundExact}{\ensuremath{9.7\times10^{-8}}}
\newcommand{\condPkkmNormPtwo}{\ensuremath{834.1}}
\newcommand{\condPkkmDeltaFloorBound}{\ensuremath{1.0\times10^{-6}}}
\newcommand{\condPkkmDeltaFloorObs}{\ensuremath{2.7\times10^{-7}}}
\newcommand{\condPkkmDeltaRoundExact}{\ensuremath{2.0\times10^{-7}}}
\newcommand{\condBits}{\ensuremath{256}}

\newcommand{\ybfShortEPDelta}{\ensuremath{1.5\times10^{-7}}}
\newcommand{\pkkmShortEPDelta}{\ensuremath{5.0\times10^{-8}}}

\newcommand{\excYbfLitDeltaFine}{\ensuremath{5.57\times10^{-4}}}

\newcommand{\juliaVersion}{1.13.2}
\newcommand{\autotortoiseVersion}{0.1.4}

%% file: supplement.tex
\clearpage
\onecolumngrid
\begin{center}
  \textbf{\large Supplemental Material for\\[0.5ex]
  ``Stable computation of black-hole ringdown across exceptional points\\
  with the Riesz projector''}
\end{center}
\setcounter{section}{0}
\setcounter{equation}{0}
\setcounter{figure}{0}
\setcounter{table}{0}
\renewcommand{\thesection}{S\arabic{section}}
\renewcommand{\theequation}{S\arabic{equation}}
\renewcommand{\thefigure}{S\arabic{figure}}
\renewcommand{\thetable}{S\arabic{table}}

Numbers without the prefix~S refer to the equations and figures of the Letter, and the numbers
of the references are those of its reference list.

\section{Conditioning of the pair signal and the inverse-cube amplification}
\label{app:error}

In this section, we give the bound that explains the flat error of the Riesz construction
and derive Eq.~\eqref{eq:law3}.

\textit{Bound for the contour construction.} Since $R_\theta-\Rpair$ and $h_t$
are analytic inside $\Gamma$, Eq.~\eqref{eq:psipair} can be written as
$\psipair(t)=-\rmi\,(2\pi\rmi)^{-1}\oint_\Gamma h_t(z)\braket{g|R_\theta(z)|f}\,\rmd z$; then, for a
perturbation $\delta H$ of the operator, the resolvent identity $\delta R_\theta=R_\theta\,\delta H\,R_\theta$ gives,
to first order,
\begin{align}
  \lvert\delta\psipair(t)\rvert&\le\frac{L_\Gamma}{2\pi}\,
  \sup_{z\in\Gamma}\lvert h_t(z)\rvert\,
  C_\Gamma^2\,\lVert g\rVert\,\lVert f\rVert\,\lVert\delta H\rVert,\notag\\
  C_\Gamma&=\sup_{z\in\Gamma}\lVert R_\theta(z)\rVert,
  \label{eq:rieszbound}
\end{align}
where $L_\Gamma$ is the length of~$\Gamma$, and the norms are the Euclidean norm of vectors and
the spectral norm of matrices. The bound contains no inverse power of~$\Delta$: on
a fixed contour, $C_\Gamma$ stays bounded as the pair coalesces at its center, because by
Eq.~\eqref{eq:Rpair} the pair part of~$R_\theta$ on~$\Gamma$ is regular at the EP. The bound is not
sharp. Since $P_\theta=(2\pi\rmi)^{-1}\oint_\Gamma R_\theta(z)\,\rmd z$
[Eq.~\eqref{eq:moments}], we have
$\lVert P_\theta\rVert\le(L_\Gamma/2\pi)\,C_\Gamma=\rho\,C_\Gamma$ for a circle of radius~$\rho$,
that is, $C_\Gamma\ge\lVert P_\theta\rVert/\rho$, and $\lVert P_\theta\rVert$ is large for our
non-normal operators. The bound shows, however, that the conditioning of the pair signal is
set by the distance from $\Gamma$ to the rest of the spectrum and by the non-normality of~$H_\theta$,
and not by the splitting inside $\Gamma$. Note that Eq.~\eqref{eq:rieszbound} is a statement on
conditioning for a perturbation of the operator on a fixed contour; that the total error of the
implementation stays flat is a numerical result.

\textit{Modal sums.} In the modal form, the pair
signal~\eqref{eq:psipair} is $\psipair=-\rmi[a_+h_t(E_+)+a_-h_t(E_-)]$. We assume that the two
modes are obtained separately and that, for each of them, the pole and the residue are those of
one and the same perturbed operator $H_\theta+\delta H_\pm$ with
$\lVert\delta H_\pm\rVert=O(\eta)$. Away from the EP, the spectral projectors of the two modes
are $P_{\theta,\pm}=\tfrac12(P_\theta\pm K_\theta/\Delta)$, and first-order perturbation theory for the
complex-symmetric operator gives $\delta E_\pm=\Tr(P_{\theta,\pm}\,\delta H)$; hence,
\begin{align}
  \delta\Ec&=\tfrac12\Tr(P_\theta\,\delta H),\qquad
  \delta(\Delta^2)=\Tr(K_\theta\,\delta H),\notag\\
  \delta\Delta&=\frac{\Tr(K_\theta\,\delta H)}{2\Delta}.
  \label{eq:dDelta2}
\end{align}
The first two expressions are regular at $\Delta=0$, because $\Ec$ and $\Delta^2$ are analytic
in the perturbation, and so are the changes $\delta p$ and $\delta k$ of~$p$ and $k$; the
splitting itself, however, changes by an amount of order $\eta/\Delta$. Writing
$c_\pm=\Tr(K_\theta\,\delta H_\pm)$ and $e_\pm=\tfrac12\Tr(P_\theta\,\delta H_\pm)$, we have
\begin{equation}
  \delta E_\pm=e_\pm\pm\frac{c_\pm}{2\Delta},\qquad
  \delta a_\pm=\mp\frac{k\,c_\pm}{4\Delta^3}\pm\frac{\delta k_\pm}{2\Delta}+\frac{\delta p_\pm}{2}
  \label{eq:modalshift}
\end{equation}
from $E_\pm=\Ec\pm\Delta$ and $a_\pm=p/2\pm k/(2\Delta)$. The error of the modal sum is
$\delta\psipair=-\rmi\sum_\pm[\delta a_\pm h_t(E_\pm)+a_\pm h_t'(E_\pm)\delta E_\pm]$.
Expanding $h_t(E_\pm)=h_t\pm\Delta h_t'+\dotsb$ about $\Ec$, we find that the terms of order
$\eta/\Delta^2$ cancel,
\begin{equation}
  \underbrace{-\frac{k\,(c_++c_-)}{4\Delta^2}h_t'}_{\delta a_\pm\,[h_t(E_\pm)-h_t]}
  +\underbrace{\frac{k\,(c_++c_-)}{4\Delta^2}h_t'}_{a_\pm h_t'\,\delta E_\pm}=0,
  \label{eq:cancel}
\end{equation}
whatever the relation between $\delta H_+$ and $\delta H_-$ is, and the terms of order
$\eta/\Delta^3$ give Eq.~\eqref{eq:law3}. At a fixed time, the expansion requires
$\lvert c_\pm\rvert\ll\lvert\Delta\rvert^2$; the leading term of second order in $\delta H_\pm$
changes the coefficient of Eq.~\eqref{eq:law3} by the relative amount
$-3(c_++c_-)/(4\Delta^2)$.

Equation~\eqref{eq:law3} distinguishes three cases. (i)~If $k\neq0$ and the difference
$c_--c_+$ is of order $\eta$, as for two modes computed independently, the error is
$O(\eta\lvert\Delta\rvert^{-3})$. (ii)~If only this difference vanishes, the
$O(\eta/\lvert\Delta\rvert)$ remainder can remain. (iii)~If
$\delta H_+=\delta H_-=\delta H$, all negative powers of~$\Delta$ vanish: the modal sum is then
nothing but the divided difference~\eqref{eq:psipair} of the analytic pair data of
$H_\theta+\delta H$, which differ from those of~$H_\theta$ by $O(\eta)$. The Riesz construction has the
property of case~(iii), as Eq.~\eqref{eq:rieszbound} shows.
For RQI per mode and for the excitation factors obtained from the zeros of the Wronskian, the
two modes are computed separately; their fitted exponents are close to $-3$
(Fig.~\ref{fig:scanfull}), as expected from case~(i). Keeping close
eigenvalues in one block, rather than separating them through ill-conditioned eigenvectors, is
the principle of the Schur--Parlett algorithm for matrix
functions~\cite{Davies:2003schur,Higham:2008functions,Higham:2010acta}; Eq.~\eqref{eq:law3}
gives the explicit form of the amplification when the block is not kept together.

\textit{Splitting of the EP by rounding.} Equation~\eqref{eq:dDelta2} also gives how closely an
EP can be realized in finite precision. Rounding the matrix elements of~$H_\theta$ to double precision
is a perturbation with $\lvert\delta H_{ab}\rvert\le u\lvert(H_\theta)_{ab}\rvert$, which to first order
splits the EP by $\lvert\Delta\rvert^2\le u\sum_{a,b}\lvert(K_\theta)_{ab}\rvert\,\lvert(H_\theta)_{ab}\rvert$,
that is, $\lvert\Delta\rvert M^2\le\condYbfDeltaFloorBound$ ($\condPkkmDeltaFloorBound$) on our
grids. The double-precision matrix at the EP parameters, treated exactly in $\condBits$-bit
arithmetic, has $\lvert\Delta\rvert M^2=\condYbfDeltaRoundExact$ ($\condPkkmDeltaRoundExact$),
in agreement with the first-order value $\lvert\Tr(K_\theta\,\delta H)\rvert^{1/2}$ to a relative
accuracy of $10^{-10}$; the double-precision contour moments, which also contain the errors of
the linear solves and of the extraction of the subspace, give $\condYbfDeltaFloorObs$
($\condPkkmDeltaFloorObs$). This is the level at which the errors of the modal sums and of RQI
saturate in Figs.~\ref{fig:scan} and~\ref{fig:scanfull}: a double-precision computation of the modal data ``at the EP''
is a computation at this distance from it. Note that this floor is not a limit on locating an
EP in double precision: Newton's method on the analytic condition $\Delta^2=0$ locates
$\varepsilon$ at the EP to a relative accuracy of $\ybfEpsDblErr$ ($\pkkmEpsDblErr$), and the
Riesz data are not affected, since $\Delta^2$ enters the pair signal~\eqref{eq:psipair}
analytically.

\section{Modal sums in the invariant subspace: breakdown and remedy}
\label{app:modal}

In this section, we explain why the modal sum formed in the invariant subspace of the pair, the
eigensplit of Fig.~\ref{fig:scan}, loses its accuracy as $\lvert\Delta\rvert^{-2}$, and how
this loss is avoided without giving up the modal form. The errors of modes that are computed
separately are the subject of Sect.~\ref{app:error}.

\textit{Two modes in one subspace.} The contour quadrature (Sect.~\ref{app:numerics}) gives an
orthonormal basis~$U$ of $\Ran P_\theta$, $U^\dagger U=1$, the $2\times2$ matrix
$B=U^\dagger H_\theta U$, and the bilinear Gram matrix $G=U^{\mathsf{T}}U$, with
$P_\theta=UG^{-1}U^{\mathsf{T}}$. This step is stable through the EP: the projector is an
integral of the resolvent over~$\Gamma$, where the resolvent is regular, and to first order
$\lVert\delta P_\theta\rVert\le L_\Gamma C_\Gamma^2\lVert\delta H\rVert/(2\pi)$ in the notation of
Eq.~\eqref{eq:rieszbound}, with no inverse power of~$\Delta$. It requires that $\Gamma$
encloses the two eigenvalues of the pair and no other, which is checked by the rank certificate
of Sect.~\ref{app:numerics}, and that $\Gamma$ stays away from the rest of the spectrum. At the
EP, $G$ stays invertible, because $\Ran P_\theta$ also contains the generalized eigenvector.
Both modal sums of this section start from these data: neither is a mode-by-mode computation
that is independent of the Riesz projector.

Since $\Ran P_\theta$ is an invariant subspace, we have
$H_\theta U=UB$; hence, the eigenvectors of~$B$,
\begin{equation}
  By_\pm=E_\pm y_\pm,\qquad E_\pm=\Ec\pm\Delta,\qquad y_\pm^\dagger y_\pm=1,
  \label{eq:Beig}
\end{equation}
give the two modes $v_\pm=Uy_\pm$ of~$H_\theta$. The matrix $GB=U^{\mathsf{T}}H_\theta U$ is
symmetric, and thus the two modes are orthogonal with respect to the bilinear form for
$E_+\neq E_-$,
\begin{equation}
  \braket{v_+|v_-}=y_+^{\mathsf{T}}Gy_-=0,\qquad
  n_\pm\equiv\braket{v_\pm|v_\pm}=y_\pm^{\mathsf{T}}Gy_\pm.
  \label{eq:biorth}
\end{equation}
The spectral projector of each mode is $P_{\theta,\pm}=v_\pm v_\pm^{\mathsf{T}}/n_\pm$, and the
residues of Eq.~\eqref{eq:apm} are
\begin{equation}
  a_\pm=\frac{\braket{g|v_\pm}\braket{v_\pm|f}}{n_\pm}.
  \label{eq:asplit}
\end{equation}
This is the eigensplit: each mode is normalized by its own bilinear norm.

\textit{Why the modal sum breaks down.} At the EP, $y_+$ and $y_-$ coalesce into a single
eigenvector, which is self-orthogonal: if $v_0$ is the eigenvector and $v_1$ is a generalized
eigenvector, $(H_\theta-\Ec)v_1=v_0$, then
$\braket{v_0|v_0}=\braket{v_0|(H_\theta-\Ec)v_1}=\braket{(H_\theta-\Ec)v_0|v_1}=0$, because
$H_\theta$ is symmetric with respect to the bilinear form. Near the EP, the norms are therefore
small,
\begin{equation}
  \lvert n_\pm\rvert=\frac{1}{\lVert P_{\theta,\pm}\rVert_2}
  \simeq\frac{2\lvert\Delta\rvert}{\lVert K_\theta\rVert_2},
  \label{eq:nsmall}
\end{equation}
where we have used $\lVert v_\pm\rVert_2=1$ and
$P_{\theta,\pm}=\tfrac12(P_\theta\pm K_\theta/\Delta)$. In floating-point arithmetic, however,
each $n_\pm$ is a sum of products of the components of a unit vector and is obtained with an
absolute error of the order of the unit roundoff~$u$, that is, with a relative error
$O(u/\lvert\Delta\rvert)$. The same relative error is carried by $a_\pm=O(k/\Delta)$. Since
$n_+$ and $n_-$ are computed independently, the errors of the two modal terms do not cancel in
the sum, and the error of the pair signal is $O(u\lvert k\rvert\lvert\Delta\rvert^{-2})$. This
is a scaling argument; the fitted exponents are $\scanYbfDSlopeSplitUnc$ and
$\scanYbfESlopeSplitUnc$ for the Gaussian model along~$d$ and along~$\varepsilon$, and
$\scanPkkmASlopeSplitUnc$ for the $\sech^2$ model (Fig.~\ref{fig:scanfull}). At the
double-precision parameters of the EP ($s=0$), the error is $\scanYbfDZeroSplit$
($\scanPkkmAZeroSplit$ for the $\sech^2$ model), that is, of the size of the signal itself.

\textit{Remedy: the dual basis.} The norms $n_\pm$ need not be formed. Let
$r=G^{-1}U^{\mathsf{T}}f$ be the coordinates of the projected source in the basis~$U$, that is,
$P_\theta f=Ur$. We expand~$r$ in the two eigenvectors at once,
\begin{equation}
  r=w_+y_++w_-y_-,\qquad\text{that is,}\qquad
  Yw=r,\qquad Y=\begin{pmatrix}y_+&y_-\end{pmatrix},
  \label{eq:dual}
\end{equation}
which is one $2\times2$ linear system for $w=(w_+,w_-)^{\mathsf{T}}$, and set
\begin{equation}
  a_\pm=\braket{g|v_\pm}\,w_\pm.
  \label{eq:adual}
\end{equation}
Then, $P_\theta f=w_+v_++w_-v_-$. In exact arithmetic, Eq.~\eqref{eq:biorth} gives
$w_\pm=\braket{v_\pm|f}/n_\pm$, and Eq.~\eqref{eq:adual} is identical to
Eq.~\eqref{eq:asplit}. The linear functionals $f\mapsto w_\pm$ are the basis dual to
$(v_+,v_-)$ in~$\Ran P_\theta$; we therefore call Eq.~\eqref{eq:adual} the modal sum with the
dual basis. The eigenvalues and the eigenvectors are the same as in the eigensplit; only the
way in which the two residues are obtained is different.

\begin{figure}[htbp]
  \centering
  \includegraphics{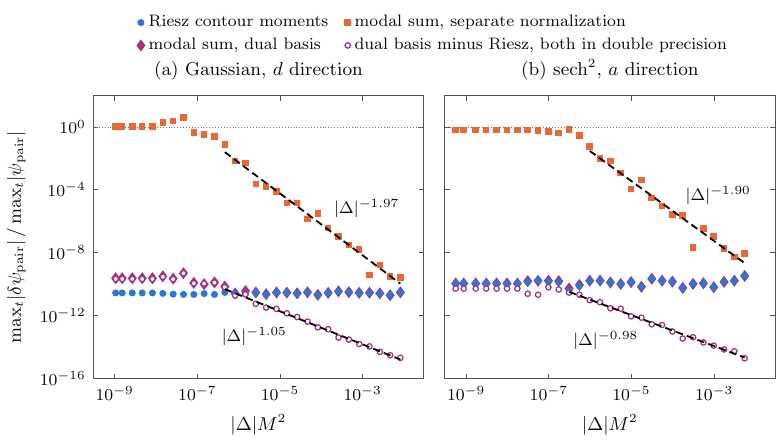}
  \caption{Relative error~\eqref{eq:errmeasure} of the two modal sums formed in the invariant
  subspace, in double precision, along the paths of Fig.~\ref{fig:scan}: (a)~the Gaussian
  model along $d$ and (b)~the $\sech^2$ model along $a$. The modal sum with separate
  normalization is the eigensplit of Fig.~\ref{fig:scan} [Eq.~\eqref{eq:asplit}], and the modal
  sum with the dual basis is Eq.~\eqref{eq:adual}; the error of the Riesz construction is shown
  for comparison. The open circles show the difference between the dual-basis sum and the Riesz
  signal, both evaluated in double precision from the same $U$, $B$, and~$G$, in the same
  normalization. The dashed lines are power-law fits, and the horizontal dotted line marks an
  error equal to the signal.}
  \label{fig:scanmodal}
\end{figure}

\textit{Numerical results.} Figure~\ref{fig:scanmodal} shows the errors of the two modal sums
along the paths of Fig.~\ref{fig:scan}. With respect to the reference, the error of the
dual-basis sum is not distinguishable from that of the Riesz construction, except for the
Gaussian model below $\lvert\Delta\rvert M^2\simeq\scanYbfDDualOnset$, where it is larger by
about one order of magnitude (by a factor of $\scanYbfDDualOverRieszZero$ at $s=0$). At $s=0$,
the errors of the Riesz construction and of the dual-basis sum are $\scanYbfDZeroRiesz$ and
$\scanYbfDZeroDual$ for the Gaussian model, and $\scanPkkmAZeroRiesz$ and $\scanPkkmAZeroDual$
for the $\sech^2$ model.

\textit{Limits of the remedy.} The dual basis does not remove the loss completely. The two
modal terms are still of order $k/\Delta$, and their sum loses accuracy as
$u\lvert k\rvert/\lvert\Delta\rvert$, that is, one decimal digit for each decade
of~$\lvert\Delta\rvert$; this is seen in the difference between the dual-basis sum and the
Riesz signal (open circles in Fig.~\ref{fig:scanmodal}). At an
exact EP, $Y$ is singular, and the modal form~\eqref{eq:apm} does not exist: what fails
there is not the subspace, but the basis of eigenvectors inside it. The Riesz
form~\eqref{eq:psipair} has neither restriction, and it requires no eigenvector.

\section{Numerical details and checks}
\label{app:numerics}

We use the sharp exterior complex scaling
\begin{equation}
  \zeta(x)=\begin{cases}
    x, & -\vsub{x}{0L}\le x\le\vsub{x}{0R},\\
    \vsub{x}{0R}+(x-\vsub{x}{0R})\,\rme^{\rmi\theta}, & x>\vsub{x}{0R},\\
    -\vsub{x}{0L}+(x+\vsub{x}{0L})\,\rme^{\rmi\theta}, & x<-\vsub{x}{0L},
  \end{cases}
  \label{eq:ecs}
\end{equation}
with the unscaled regions of Table~\ref{tab:ep}; the numerical parameters are collected in
Table~\ref{tab:param}. The radius $r(\zeta)$ on the scaled rays is obtained by continuing the
inverse tortoise map of \texttt{AutoTortoise.jl}~\cite{AutoTortoise} along the ray; it agrees
with the closed form in terms of the Lambert function to $\valTortoise$.

\begin{table*}[htbp]
  \centering\small
  \caption{Exceptional points of the Gaussian model~\eqref{eq:VG} and of the $\sech^2$
  model~\eqref{eq:VS}. All entries are obtained in this work; none is quoted from the
  literature (for the comparison with the literature, see the text). $\omega_1$ is the least
  damped mode after the pair in a dense eigendecomposition of the ECS matrix,
  $[-\vsub{x}{0L},\vsub{x}{0R}]$ is the unscaled region of the ECS contour, and
  $\lVert P_\theta\rVert_2$ is the norm of the Riesz projector on our grids.}
  \label{tab:ep}
  \begin{tabular}{@{}lll@{}}
  \toprule
   & Gaussian model & $\sech^2$ model \\
  \midrule
  $\vsub{\varepsilon}{EP}M^2$ & $\ybfEpsEPshort$ & $\pkkmEpsEPshort$ \\
  $\vsub{d}{EP}/M$, $\vsub{a}{EP}/M$ & $\ybfDEPshort$ & $\pkkmAEPshort$ \\
  $\omegaEP M$ & $\ybfOmegaEPshort$ & $\pkkmOmegaEPshort$ \\
  $\omega_1M$ & $\tdYbfNextMode$ & $\tdPkkmNextMode$ \\
  \midrule
  $[-\vsub{x}{0L},\vsub{x}{0R}]/M$ & $\onsetYbf$ & $\onsetPkkm$ \\
  $\lVert P_\theta\rVert_2$ & $\condYbfNormPtwo$ & $\condPkkmNormPtwo$ \\
  \bottomrule
  \end{tabular}
\end{table*}

We use ECS instead of the uniform complex scaling $x\to x\rme^{\rmi\theta}$ of
Refs.~\cite{Ogawa:2026veu,Ogawa:2026opj,Ogawa:2026cgq,Morikawa:2026fzn} because of the analytic
continuation of the bumps: to uncover the pair, the scaling angle has to exceed
$\lvert\arg\omegaEP\rvert$, that is, about $18^\circ$ and $16^\circ$ for the two models, whereas
on a rotated ray through the origin the Gaussian bump~\eqref{eq:VG} with $d\simeq14M$ is larger
at $\theta=20^\circ$ than on the real axis by a factor of order $10^{13}$, and the $\sech^2$
bump~\eqref{eq:VS} has a pole on the ray already at $\theta\simeq8^\circ$. With ECS, only the
tail of the bump beyond $\vsub{x}{0R}$ is continued (for the Gaussian bump, this requires
$\theta<\pi/4$), and sources and observers stay on the physical axis~\cite{Morikawa:2026fzn}.

The weak form of Eq.~\eqref{eq:master} on the contour is discretized with a FEDVR
basis~\cite{Rescigno:2000fedvr} with Dirichlet conditions at the ends; sources and observers
are placed at element boundaries, and the basis is rescaled so that the bilinear overlap matrix
(which contains the Jacobian $\rmd\zeta/\rmd x$ of the contour) is the identity. The matrix is
assembled in extended precision and rounded once to the working precision; its dimension is
$N\simeq1800$--$1900$. Note that,
with ECS, the conditioning of the cluster quantities is set by the size of the unscaled region:
the QNM eigenfunctions grow as $\rme^{\lvert\im\omega\rvert\lvert x\rvert}$ up to the onsets,
and the norm of~$P_\theta$ grows roughly as $\rme^{2\lvert\im\omega\rvert\vsub{x}{0R}}$. We therefore
place the onsets just beyond the bump.

The Riesz projector~$P_\theta$ of Eq.~\eqref{eq:moments} is an $N\times N$ matrix of rank
two, and we do not form it. Instead, we apply it to a block~$V$ of six column vectors by the
midpoint rule on the circle~$\Gamma$ with center~$z_0$ and radius~$\rho$
(Table~\ref{tab:param}),
\begin{equation*}
  P_\theta V\simeq\sum_{j=1}^{n}w_j\,(z_j-H_\theta)^{-1}V,\qquad
  z_j=z_0+\rho\,\rme^{\rmi\phi_j},\quad
  w_j=\frac{\rho}{n}\,\rme^{\rmi\phi_j},\quad
  \phi_j=\frac{2\pi}{n}\Bigl(j-\frac12\Bigr),
\end{equation*}
with $n=\nContourStd$ nodes. For each node, one banded LU factorization of $z_j-H_\theta$
is computed and used for all columns of~$V$. The entries of~$V$ are pseudo-random complex
numbers (real and imaginary parts uniformly distributed in $[-1/2,1/2)$, generated from a fixed
seed); they only serve to probe the range of~$P_\theta$. Since $P_\theta$ has rank two, all
columns of $P_\theta V$ lie in the two-dimensional space $\Ran P_\theta$, and for a generic~$V$
they span it. Two columns would be enough for this purpose; with six columns, we also count the
eigenvalues inside~$\Gamma$: in a column-pivoted Gram--Schmidt orthonormalization of
$P_\theta V$, the norm of the third pivot column is smaller than that of the second one by ten
or more orders of magnitude, which certifies that the rank is two. The first two
orthonormalized columns form the basis~$U$ of $\Ran P_\theta$, with $U^\dagger U=1$. The first
moment $M_{1,\theta}V$ follows from the same factorizations with the weights $w_jz_j$ and is used
only as a check, through $M_{1,\theta}V=H_\theta P_\theta V$.

Since $\Ran P_\theta$ is invariant under~$H_\theta$, we have $H_\theta U=UB$ with the
$2\times2$ matrix $B=U^\dagger H_\theta U$, whose eigenvalues are~$E_\pm$; hence,
$\Ec=\tfrac12\Tr B$ and $\Delta^2=\tfrac12\Tr(B-\Ec)^2$, without diagonalizing~$B$. Since
$H_\theta$ is complex symmetric, so are $P_\theta$ and~$K_\theta$, and with the bilinear Gram matrix
$G=U^{\mathsf{T}}U$, we have $P_\theta=UG^{-1}U^{\mathsf{T}}$ and
$K_\theta=U(B-\Ec)G^{-1}U^{\mathsf{T}}$. The matrix elements
$p=g^{\mathsf{T}}UG^{-1}U^{\mathsf{T}}f$ and $k=g^{\mathsf{T}}U(B-\Ec)G^{-1}U^{\mathsf{T}}f$ are
thus obtained from $2\times2$ matrices and the vectors $U^{\mathsf{T}}f$ and $U^{\mathsf{T}}g$,
and the norm of the projector in Table~\ref{tab:ep} is
$\lVert P_\theta\rVert_2=\lVert G^{-1}\rVert_2$, because $U$ and its complex conjugate have
orthonormal columns. At the EP, the eigenvector is self-orthogonal, but $G$ stays
invertible because $\Ran P_\theta$ also contains the generalized eigenvector.

\begin{table*}[htbp]
  \centering\small
  \caption{Numerical parameters. The first three rows are the settings of the Riesz
  construction and of its reference; the other rows are those of the checks and of the
  constructions used for comparison. Values in parentheses are for the $\sech^2$ model.}
  \label{tab:param}
  \begin{tabular}{@{}lp{0.76\textwidth}@{}}
  \toprule
  ECS and FEDVR & Scaling angle $\theta=\thetaStd$ in Eq.~\eqref{eq:ecs}, with the
    onsets of Table~\ref{tab:ep}; scaled rays of length at least $\LboxStd\,M$ on each side, with
    Dirichlet conditions at their ends. $\orderStd$ Gauss--Lobatto points per element; elements
    of size $\hCoreStd\,M$ in the unscaled region; on the scaled rays, each element is larger than
    the previous one by a factor of $1.3$, up to $4M$; $\vsub{x}{s}$ and $\vsub{x}{o}$ are
    element boundaries \\
  Contour~$\Gamma$ & Circle $\lvert z-z_0\rvert=\rho$ with $z_0=\omega_0^2$,
    $\omega_0M=0.3654-0.1174\,\rmi$ ($0.3689-0.1072\,\rmi$), and $\rho=\rhoStd\,M^{-2}$; for
    $s\ge0.05$, $\rho=0.045\,M^{-2}$. Midpoint rule with $n=\nContourStd$ nodes; block~$V$ of six
    columns \\
  Reference values & The same computation on the same mesh in $\bitsRef$-bit
    arithmetic, with $n=96$ nodes \\
  Jost solutions & Integrated along the ECS contour with the Dormand--Prince
    scheme~\cite{Dormand:1980}, relative tolerance $10^{-13}$; $\psiin$ is started from
    the plane wave at $110M$ beyond the left onset, and $\psiout$ from the asymptotic
    series in $1/r$ (at most $40$ terms) at $140M$ or more beyond the right onset; contour
    integrals with $48$ nodes on the same circle \\
  RQI per mode & Pseudo-random start vector; initial shifts
    $\Ec\pm(1.2\Delta+10^{-9}M^{-2})$, with $\Ec$ and $\Delta$ of the Riesz construction;
    at most $40$ iterations (the quotient then no longer improves) \\
  Excitation factors & Newton's method for the zeros of the Wronskian, started from the
    zeros given by the Jost contour integrals; tolerance $10^{-13}$, at most eight steps \\
  Scan & $s=10^{-1}$, \dots, $10^{-15}$ in steps of half a decade, and $s=0$;
    $\psipair(t)$ sampled every $0.5M$ \\
  Time evolution & Real axis without complex scaling; eleven points per element; elements
    of size $M/2$; first echo of the walls at $t=\tdYbfHorizon\,M$ ($\tdPkkmHorizon\,M$); change
    of $\Psi(t,\vsub{x}{o})$ under a doubling of the element size at most $\tdYbfBoxConv$ \\
  \bottomrule
  \end{tabular}
\end{table*}

The EP is first found in double precision by Newton's method for
$\re\Delta^2=\im\Delta^2=0$, starting from the parameter values quoted in
Refs.~\cite{Yang:2025bhqnmres,PanossoMacedo:2025ep}, and then refined in $\bitsEP$-bit arithmetic
on the identical mesh; at the refined point, $\lvert\Delta^2\rvert M^4<10^{-42}$ and $K_\theta\neq0$. The
scans of Fig.~\ref{fig:scan} start from
\begin{align}
  \varepsilon M^2&=\ybfEpsEP,\notag\\
  d/M&=\ybfDEP,\notag\\[3pt]
  \varepsilon M^2&=\pkkmEpsEP,\notag\\
  a/M&=\pkkmAEP
  \label{eq:qEP}
\end{align}
for the Gaussian model and the $\sech^2$ model, respectively. The digits beyond those of
Table~\ref{tab:ep} are necessary here: the rounded values of the table are at
$\lvert\Delta\rvert M^2=\ybfShortEPDelta$ and $\pkkmShortEPDelta$ from the EP. The parameters
$q(s)$ are rounded to double precision, and the same rounded values are used in the reference
computation.

\textit{Checks.} Without a bump, the fundamental $\ell=2$ mode agrees with Leaver's
value~\cite{Leaver:1985ax} to $\valSchwRW$, also for the Zerilli
potential~\cite{Zerilli:1970se}. The
EP of the Gaussian model is consistent with the values $\varepsilon M^2=\ybfEpsLit$ and
$\vsub{d}{Y}/M=\ybfDYLit$ quoted in Ref.~\cite{Yang:2025bhqnmres}, where
$\vsub{d}{Y}=d+2M\log2$ differs from our coordinate~$d$ by the additive constant of the
tortoise coordinate, and it agrees to all digits
given with $\varepsilon M^2=0.00508294$, $\vsub{d}{Y}/M=15.6976$, and
$\omegaEP M=0.365369-0.117441\,\rmi$, which were obtained in Ref.~\cite{Liu:2026plunge} from
the double zero of the Wronskian.
If the values quoted in Ref.~\cite{Yang:2025bhqnmres} are used as they stand as numerical
inputs, we find $\lvert\Delta\rvert M^2=\excYbfLitDeltaFine$; since our EP parameters round to the
same values, the quoted digits do not determine the residual splitting of the original
calculation.

Table~\ref{tab:budget} lists the changes of~$\Ec$, $p$, and $\vsub{\varepsilon}{EP}$ when the
scaling angle, the ECS onsets, the polynomial order, the element size, the box length, and the
contour are varied, all in $\bitsRef$-bit arithmetic. The cluster data are independent
of~$\theta$ and of the onsets to $10^{-18}$ or better, and the largest change of $\Ec M^2$
under refinement is $\ybfBudgetEcMax$ for the Gaussian model; the position of the EP changes by
$\ybfOmegaUnc$ ($\pkkmOmegaUnc$) in $\omegaEP M$. The coarse variants in the middle block show
the convergence: nine instead of eleven Gauss--Lobatto points change $\Ec$ by
$\ybfBudgetEcOrderNine$, and $32$ instead of $96$ contour nodes by
$\ybfBudgetEcNodesThirtyTwo$. The rounding error of double precision in the last row is many
orders of magnitude larger than all discretization errors; the comparisons with the reference
in Eq.~\eqref{eq:errmeasure} thus measure rounding only.

\begin{table*}[htbp]
  \centering\small
  \caption{Error budget at the EP. The reference is $\bitsRef$-bit arithmetic with $96$
  contour nodes. Upper block: variants at least as fine as the reference; middle block: coarser
  variants; last row: rounding error of the double-precision computation.}
  \label{tab:budget}
  \input{generated/tab_budget}
\end{table*}

As a check that does not use the FEDVR matrix, we integrate the Jost solutions
$\psiin\sim\rme^{-\rmi\omega x}$ (horizon) and $\psiout\sim\rme^{+\rmi\omega x}$ (infinity)
along the ECS path: each solution is started on the scaled ray on its side, where it
decays away from the onset for $\theta>-\arg\omega$, and is integrated inward into the
unscaled region. With the Wronskian $W=\psiin\psiout'-\psiin'\psiout$, the Green function
is $G(\vsub{x}{o},\vsub{x}{s};z)=\psiin(\vsub{x}{s})\psiout(\vsub{x}{o})/W$ for
$\vsub{x}{s}<\vsub{x}{o}$, and the transmission amplitude is $\calT=2\rmi\omega/W$. The contour
integrals of $\partial_zW/W$ around the pair with the weights $1$, $z$, and $z^2$ give the number
of enclosed modes, $\Ec$, and $\Delta^2$, and those of~$G$ and $zG$ give $p$ and $k$. This
matrix-free benchmark agrees with the FEDVR results to $\scanYbfDJostEc$ in~$\Ec$ and
$\scanYbfDJostP$ in~$p$ for the Gaussian model, and to $\scanPkkmAJostEc$ and $\scanPkkmAJostP$
for the $\sech^2$ model (medians over the scans).

\textit{Coefficients at the EP.} For the Gaussian kick of Fig.~\ref{fig:timedomain}, the
coefficients of Eq.~\eqref{eq:D0D1} at the EP of the Gaussian model are
\begin{align}
  D_0&=\ybfDzeroGauss,\notag\\
  D_1M&=\ybfDoneGauss.
  \label{eq:D0D1num}
\end{align}
These coefficients change by at most $\ybfDzeroVarDbl$ (relative) in double precision when
$\theta$, the ECS onsets, and the contour are varied.

\begin{figure*}[htbp]
  \centering
  \includegraphics{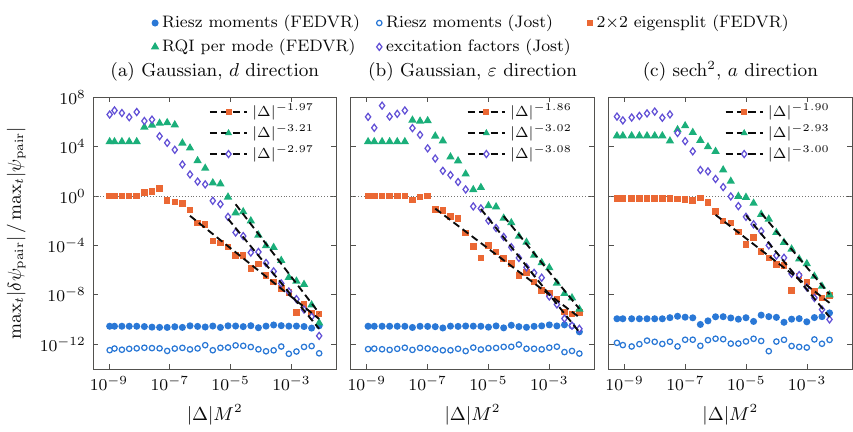}
  \caption{The same as Fig.~\ref{fig:scan}, with all constructions and along three paths:
  (a)~Gaussian model along $d$, (b)~Gaussian model along $\varepsilon$, and (c)~$\sech^2$ model
  along $a$. Filled markers use the FEDVR matrix: Riesz contour moments, the
  $2\times2$ eigensplit, and RQI per mode. Open markers use the Jost
  solutions and no matrix: the contour integral around the pair (open circles; shown is
  its difference from the $\bitsRef$-bit FEDVR result, that is, a difference between two
  discretizations and not a rounding error) and the excitation factors computed for one mode at
  a time (open diamonds). The dashed lines
  are power-law fits, that is, least-squares fits of $\log_{10}\epsilon_\psi$ to
  $\log_{10}\lvert\Delta\rvert$ over the points with $10^{-13}<\epsilon_\psi<0.1$ whose
  $\lvert\Delta\rvert$ is larger than three times the smallest one ($10$ to $27$ points). The
  error of the excitation factors saturates closer to the EP than those
  obtained from the FEDVR matrix, at a level set by the errors of the integrated Wronskian.}
  \label{fig:scanfull}
\end{figure*}

\textit{Modes computed on their own.} In addition to the eigensplit of Fig.~\ref{fig:scan}, Fig.~\ref{fig:scanfull} contains two
constructions in which each mode is computed on its own. In the first one, each mode is
obtained by RQI with the bilinear Rayleigh quotient and the same matrix as the Riesz
construction. In the second one, each zero $\omega_n$ of the Jost Wronskian
is found by Newton's method, and the residue is
$a_n=2\omega_n\,\psiin(\vsub{x}{s};\omega_n)\psiout(\vsub{x}{o};\omega_n)/\partial_\omega W(\omega_n)$,
with $\partial_\omega W$ from the variational equations; this is the standard method of
excitation factors~\cite{Leaver:1986gd,Andersson:1996cm,Berti:2006wq}, with the same Jost
solutions as the matrix-free benchmark. We did not attempt to improve these constructions.
Along the three paths of Fig.~\ref{fig:scanfull}, the fitted exponents are
$\scanYbfDSlopeRQIUnc$, $\scanYbfESlopeRQIUnc$, and $\scanPkkmASlopeRQIUnc$ for RQI, and
$\scanYbfDSlopeJostUnc$, $\scanYbfESlopeJostUnc$, and $\scanPkkmASlopeJostUnc$ for the
excitation factors (the standard error of the last digit in parentheses); those of the Riesz
construction, $\scanYbfDSlopeRieszUnc$, $\scanYbfESlopeRieszUnc$, and
$\scanPkkmASlopeRieszUnc$, are consistent with zero. For the Gaussian model along $d$, the errors reach the size of the signal
at $\lvert\Delta\rvert M^2\simeq\scanYbfDFailRQI$ (RQI) and $\scanYbfDFailJost$ (excitation
factors).

Note that the Jost solutions enter Fig.~\ref{fig:scanfull} in two ways. The open circles
show the pair signal of the matrix-free benchmark, that is, of the contour integral of the Jost
Green function around the pair, as its difference from the $\bitsRef$-bit FEDVR reference. This
difference compares two independent discretizations, and it is flat through the EP. It is
smaller than the rounding error of the double-precision FEDVR result (filled circles); for a
point source and a point observer, the Jost contour integral is thus the more accurate of the
two in double precision. We nevertheless use the Jost solutions only for checks, for the
comparison with excitation factors, and for the weights of Sect.~\ref{app:response}, because
the construction of this Letter is the Riesz projector of the discretized operator, which
requires only linear solves with $z-H_\theta$ and not the reduction to an ordinary differential
equation with known asymptotic solutions. The open diamonds use the same Jost solutions for one
mode at a time, and their error grows as $\lvert\Delta\rvert^{-3}$. That is, this growth is not
caused by the FEDVR matrix or by RQI: it appears when the two modes are computed separately, as
expected from Eq.~\eqref{eq:law3}, and it is absent when the same solutions are used for the
pair as a whole.

The error laws translate directly into arithmetic cost. Table~\ref{tab:bits} gives the number
of bits that the eigensplit and RQI need to reach the double-precision accuracy of the Riesz
construction. The requirement grows by $\bitsYbfSplitPerDecade$ and $\bitsYbfRQIPerDecade$ bits
per decade of $\lvert\Delta\rvert$ for the Gaussian model, and by $\bitsPkkmSplitPerDecade$ and
$\bitsPkkmRQIPerDecade$ for the $\sech^2$ model; these are close to $2\log_210\simeq6.6$ and
$3\log_210\simeq10.0$, as expected from $\lvert\Delta\rvert^{-2}$ and
$\lvert\Delta\rvert^{-3}$.

\begin{table*}[htbp]
  \centering\small
  \caption{Arithmetic precision (bits) with which the mode-by-mode constructions reach the
  double-precision error of the Riesz construction (``target''). The errors were computed with
  $53$, $64$, $80$, $96$, $112$, and $128$ bits against a $320$-bit reference, and
  $\log_{10}\epsilon_\psi$ was interpolated linearly in the number of bits. Double precision has
  $53$ bits.}
  \label{tab:bits}
  \input{generated/tab_bits}
\end{table*}

\textit{Code.} The code used in this work is an implementation of the numerical procedure given
in Appendix~A of Ref.~\cite{Morikawa:2026fzn}, to which the mode-by-mode baselines and the
independent checks of this section are added. It is written in
Julia~\juliaVersion~\cite{Bezanson:2017} and uses
\texttt{AutoTortoise.jl}~\autotortoiseVersion~\cite{AutoTortoise} for the tortoise coordinate.

\section{Other response quantities}
\label{app:response}

Several observables are obtained from the resolvent after multiplication by a $z$-dependent
weight $w(z)$, for instance, the inverse of Jost solutions evaluated at the source or at the
observer. If $w(z)$ is analytic inside $\Gamma$, the singular part of $w(z)\braket{g|R_\theta(z)|f}$
at the pair again has the form of Eq.~\eqref{eq:Rpair},
\begin{gather}
  \frac{(z-\Ec)\,p_w+k_w}{(z-\Ec)^2-\Delta^2},\notag\\
  \begin{aligned}
  p_w&=\frac{1}{2\pi\rmi}\oint_\Gamma w(z)\,\braket{g|\Rpair(z)|f}\,\rmd z,\\
  k_w&=\frac{1}{2\pi\rmi}\oint_\Gamma (z-\Ec)\,w(z)\,\braket{g|\Rpair(z)|f}\,\rmd z.
  \end{aligned}
  \label{eq:weighted}
\end{gather}
At the EP, $p_w=w(\Ec)p+w'(\Ec)k$ and $k_w=w(\Ec)k$. Like $p$ and $k$, the weighted data are
analytic in the parameters through the EP. In this section, we use Eq.~\eqref{eq:weighted}
with three weights built from the Jost solutions $\psiin(x;z)$ and $\psiout(x;z)$ of
Sect.~\ref{app:numerics}, evaluated at fixed positions,
\begin{align*}
  w(z)&=\frac{1}{\psiout(x_a;z)\,\psiout(x_b;z)}
  &&\text{for the excitation factors,}\\
  w(z)&=\frac{1}{\psiout(\vsub{x}{o};z)}
  &&\text{for the waveform at null infinity,}\\
  w(z)&=\frac{1}{\psiin(\vsub{x}{s};z)\,\psiout(\vsub{x}{o};z)}
  &&\text{for the transmission amplitude;}
\end{align*}
in each case, the weight removes the dependence of the matrix element on these positions,
as explained below. Numerically, the Jost solutions are integrated at the frequencies
$\omega_j=\sqrt{z_j}$ ($\im\omega_j<0$) of the nodes~$z_j$ of~$\Gamma$, and $p_w$ and $k_w$ are
the midpoint sums of $w(z_j)\braket{g|\Rpair(z_j)|f}$ and of
$(z_j-\Ec)\,w(z_j)\braket{g|\Rpair(z_j)|f}$, where $\braket{g|\Rpair(z)|f}$ is the rational
function~\eqref{eq:Rpair} with $\Ec$, $\Delta^2$, $p$, and~$k$ of the Riesz construction. The
denominator of each weight must have no zero inside $\Gamma$. Note that
$\psiout(x;z)$ vanishes at the QNM frequencies of the half-line problem with a Dirichlet wall
at~$x$, and for $x$ to the left of the bump such a zero can lie inside $\Gamma$; at all
positions used below, the winding numbers of $\psiout(x;z)$ and of $N(z)$ along $\Gamma$ are
zero.

Note that this section follows the Letter: near the EP, we extract the contribution of the
pair by complex scaling and the contour integral around the pair, that is, by the Riesz
projector, and not from the two modes one at a time. The Riesz construction enters through
$\Ec$, $\Delta^2$, $p$, and~$k$ only; with the weights, these pair data give the contribution of
the pair to the three quantities, which is regular through the EP. The modal form is again
singular: by Eq.~\eqref{eq:weighted}, the residues at the two modes are
$p_w/2\pm k_w/(2\Delta)$, and when the two modes are computed separately, as in the standard
method of excitation factors, the sum of the two modal terms loses accuracy as
$\lvert\Delta\rvert^{-3}$ (Fig.~\ref{fig:scanfull} for the pair signal). The quantities
themselves are defined by the Jost solutions, through $\vsub{A}{out}/W$, $\calA_f$, and $1/W$
below. In the present one-dimensional problem, the same contour integrals can therefore be
evaluated also without the matrix~$H_\theta$, with the Jost solutions integrated along the same
ECS contour; we use such values as independent checks for the excitation factors and for the
transmission amplitude, and the time evolution for the waveform at null infinity.

\textit{Excitation factors.} The excitation factor of a QNM is defined from the asymptotic
amplitudes of the horizon solution,
$\psiin\to\vsub{A}{in}\rme^{-\rmi\omega x}+\vsub{A}{out}\rme^{+\rmi\omega x}$ for $x\to\infty$,
as $B_n=\vsub{A}{out}/(2\omega\,\rmd\vsub{A}{in}/\rmd\omega)$
at~$\omega_n$~\cite{Leaver:1986gd,Berti:2006wq,Zhang:2013ksa}, and does not depend on
the source; since
$W=2\rmi\omega\vsub{A}{in}$, $B_n$ is $\rmi$ times the residue of $\vsub{A}{out}/W$ in~$\omega$.
With the second Jost solution $\psi_-\sim\rme^{-\rmi\omega x}$ at infinity, we have
$\psiin=\vsub{A}{in}\psi_-+\vsub{A}{out}\psiout$; then, for $x_a<x_b$,
\begin{equation}
  \frac{\braket{x_b|R_\theta(z)|x_a}}{\psiout(x_a;z)\,\psiout(x_b;z)}
  =\frac{\vsub{A}{out}}{W}+\frac{\psi_-(x_a;z)}{2\rmi\omega\,\psiout(x_a;z)},
  \label{eq:AoutW}
\end{equation}
where the second term has no pole at the QNMs. The pair part of $\vsub{A}{out}/W$ is therefore
given by the weighted data of $\braket{x_b|\Rpair|x_a}$ with the weight
$w=1/[\psiout(x_a;z)\psiout(x_b;z)]$, which we denote by $(b_P,b_K)$; we take $x_a$ and $x_b$
to the right of the bump. The individual excitation factors follow from Eq.~\eqref{eq:apm},
\begin{equation}
  B_\pm=\frac{\rmi}{2\omega_\pm}\Bigl(\frac{b_P}{2}\pm\frac{b_K}{2\Delta}\Bigr),
  \label{eq:Bpm}
\end{equation}
and diverge as $1/\Delta$. At the EP, we have
\begin{align}
  \frac{\vsub{A}{out}}{W}&=\frac{\beta_{-2}}{(\omega-\omegaEP)^2}
  +\frac{\beta_{-1}}{\omega-\omegaEP}+\text{regular},\notag\\
  \beta_{-2}&=\frac{b_K}{4\omegaEP^2},\quad
  \beta_{-1}=\frac{b_P}{2\omegaEP}-\frac{b_K}{4\omegaEP^3},
  \label{eq:beta}
\end{align}
and the two combinations
\begin{align}
  \vsub{B}{sum}&\equiv\lim_{\Delta\to0}(B_++B_-)=\rmi\beta_{-1},\notag\\
  \vsub{B}{gap}&\equiv\lim_{\Delta\to0}(B_+-B_-)(\omega_+-\omega_-)=2\rmi\beta_{-2}
  \label{eq:BsumBgap}
\end{align}
are finite: $\vsub{B}{sum}$ is the limit of the sum considered in
Refs.~\cite{Oshita:2025unstablechords,Rossi:2026kds}, and $\vsub{B}{gap}$ is that of the product
shown to be finite in Ref.~\cite{OuldElHadj:2026princess}. In the parametrization
$\omega_\pm=\omegaEP(1\pm\delta)$ and $B_\pm=\vsub{B}{EP}(1\pm b/\delta)/2$ of
Ref.~\cite{PanossoMacedo:2025ep}, we have $\vsub{B}{EP}=\vsub{B}{sum}$ and
$b=\vsub{B}{gap}/(2\vsub{B}{sum}\omegaEP)$.

Table~\ref{tab:excitation} gives the result. In double precision, three choices of $(x_a,x_b)$, that is,
$(\vsub{x}{o},\vsub{x}{o}+M)$, $(\vsub{x}{o}-M,\vsub{x}{o}+M)$, and
$(\vsub{x}{o}-M,\vsub{x}{o})$ with $\vsub{x}{o}=\xObsYbf\,M$ ($\xObsPkkm\,M$) for the
Gaussian ($\sech^2$) model,
give the same $(b_P,b_K)$ to $\excYbfSpread$ ($\excPkkmSpread$ for the $\sech^2$ model), and the
values obtained from the Jost Green function alone, that is, with
$\braket{x_b|\Rpair(z)|x_a}$ in Eq.~\eqref{eq:weighted} replaced by
$G(x_b,x_a;z)=\psiin(x_a;z)\psiout(x_b;z)/W(z)$ of the matrix-free check of
Sect.~\ref{app:numerics}, agree to $\excYbfJost$ ($\excPkkmJost$);
the double-precision values differ from those of the table by the same amounts, which are due
to the rounding of the double-precision Riesz data. For the fundamental mode of the unperturbed potential, the same procedure, with the Riesz
projector of this single mode, gives
$B_0=\excSchwBzero$, which agrees to $\excSchwBzeroLitDiff$ with the six digits tabulated for the Regge--Wheeler equation in
Ref.~\cite{Zhang:2013ksa}. Away from the EP, $B_++B_-$ and $(B_+-B_-)(\omega_+-\omega_-)$
approach their values at the EP linearly in~$s$ (at $\lvert s\rvert=0.1$, they differ from
these values by less than $2\%$), while the individual factors grow as
$1/\lvert\Delta\rvert$; at the parameters quoted in
Refs.~\cite{Yang:2025bhqnmres,PanossoMacedo:2025ep}
($\lvert\Delta\rvert M^2=\excYbfLitDelta$ and $\excPkkmLitDelta$), they are
$B_\pm=\excYbfLitBPlus$, $\excYbfLitBMinus$ and $B_\pm=\excPkkmLitBPlus$,
$\excPkkmLitBMinus$, respectively, one to two orders of magnitude larger than their sum.

\begin{table*}[htbp]
  \centering\small
  \caption{Regular excitation data of the pair at the EP, Eqs.~\eqref{eq:beta}
  and~\eqref{eq:BsumBgap}, the parameter $b$ of Ref.~\cite{PanossoMacedo:2025ep}, and the
  coefficients of the pair waveform at null infinity for the Gaussian kick,
  Eq.~\eqref{eq:nullinf}, computed in $128$-bit arithmetic for both the Riesz data and the Jost
  solutions (relative tolerance $10^{-18}$). The last row is the uncertainty $u$ of $(b_P,b_K)$,
  estimated from the spread over three point pairs, the difference from the matrix-free Jost
  result, and the changes under a larger tolerance and other starting points of the integration;
  all digits shown are significant.}
  \label{tab:excitation}
  \input{generated/tab_excitation_hp}
\end{table*}

\textit{Waveform at null infinity.} For $x$ beyond the support of the source,
$\braket{x|R_\theta(z)|f}=\psiout(x;z)\,\calA_f(z)$ with
$\calA_f=W^{-1}\int\psiin f\,\rmd x'$; since $\psiout\to\rme^{\rmi\omega x}$, the field at
large $x$ depends on the retarded time $u=t-x$ only. For a source with a Gaussian tail, the
equality holds up to a term that is regular at the pair, as long as $\psiout(x;z)$ has no zero
inside $\Gamma$. The weighted data $(p_\infty,k_\infty)$ of $\braket{\vsub{x}{o}|\Rpair|f}$
with the weight $w=1/\psiout(\vsub{x}{o};z)$ are therefore the pair data of~$\calA_f$; they do
not depend on~$\vsub{x}{o}$ (to $\excYbfFarSpread$ and $\excPkkmFarSpread$ for the two models, when
$\vsub{x}{o}$ is decreased from $\xObsYbf\,M$ and $\xObsPkkm\,M$, respectively, by $M$ and by~$2M$),
and at the EP the pair waveform at null infinity is
\begin{equation}
  \psipair^\infty(u)=(D_0^\infty+D_1^\infty u)\,\rme^{-\rmi\omegaEP u},
  \label{eq:nullinf}
\end{equation}
where $D_0^\infty$ and $D_1^\infty$ are given by Eq.~\eqref{eq:D0D1} with
$(p,k)\to(p_\infty,k_\infty)$ (Table~\ref{tab:excitation}). As a check, with the weight
$\psiout(\vsub{x}{far};z)/\psiout(\vsub{x}{o};z)$ for an observer at
$\vsub{x}{far}=\excYbfXfar\,M$ ($\excPkkmXfar\,M$ for the $\sech^2$ model), far outside the
unscaled region, the pair signal differs from the time evolution on the real axis observed
at~$\vsub{x}{far}$ by $\excYbfFarRelLate$ for $60\le u/M\le100$ in the Gaussian model, and by
$\excPkkmFarRelLate$ in the $\sech^2$ model, where the neighboring mode again contributes.

\textit{Transmission amplitude.} The full transmission amplitude follows from the resolvent at
real frequency,
$\calT(\omega)=2\rmi\omega\braket{\vsub{x}{o}|R_\theta(\omega^2)|\vsub{x}{s}}/N(\omega^2)$ with
$N(z)=\psiin(\vsub{x}{s};z)\psiout(\vsub{x}{o};z)$; this agrees with $2\rmi\omega/W$ to
$\ybfTransJost$ for $0.05\le\omega M\le0.8$. If $R_\theta$ is simply replaced by~$\Rpair$ in this
formula, the result depends on the positions (at the EP and $\omega M=0.365$, it is
$\ybfTransPairPointwiseStd$ for $(\vsub{x}{s},\vsub{x}{o})=(4,18)M$ and
$\ybfTransPairPointwiseAlt$ for $(-3,19)M$), because $N$ is evaluated at real $\omega$ while the
pair data carry the profile of the QNM eigenfunctions. A position-independent pair part is
obtained from the weighted data with $w=1/N$, that is, by dividing by~$N$ inside the contour
integral,
\begin{align}
  \vsub{\calT}{pair}(\omega)&=2\rmi\omega\,\frac{1}{2\pi\rmi}\oint_\Gamma
  \frac{\braket{\vsub{x}{o}|\Rpair(z')|\vsub{x}{s}}}{N(z')\,(z_\omega-z')}\,\rmd z',
  \notag\\
  \vsub{\calT}{rest}&=\calT-\vsub{\calT}{pair},
  \label{eq:Tpair}
\end{align}
where $z_\omega=\omega^2$ lies outside $\Gamma$. Since
$\braket{\vsub{x}{o}|R_\theta|\vsub{x}{s}}/N=1/W$ exactly and $R_\theta-\Rpair$ is analytic inside $\Gamma$,
Eq.~\eqref{eq:Tpair} is $2\rmi\omega$ times the principal part of $1/W$ at the pair, provided
that $N$ has no zeros inside $\Gamma$. Numerically, four choices of
$(\vsub{x}{s},\vsub{x}{o})$, that is, $(4,18)M$, $(-3,19)M$, $(0,10)M$, and $(2,15)M$, give the same $\vsub{\calT}{pair}$ to $\ybfTransPairSpread$, and
$\vsub{\calT}{pair}$ agrees with the principal part computed from $W$ alone to
$\ybfTransPairJost$. In Ref.~\cite{Morikawa:2026fzn}, the pair part is defined instead through
the plane-wave matrix element of $V\Rpair V$; both definitions assign the full singular part of
$\calT$ at the cluster to the pair and differ only by a function analytic near the cluster.

\begin{figure*}[htbp]
  \centering
  \includegraphics{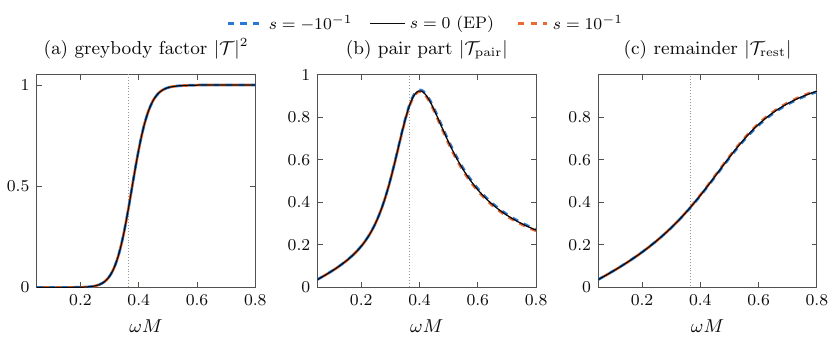}
  \caption{Gaussian model: (a)~greybody factor $\lvert\calT\rvert^2$, (b)~pair part
  $\lvert\vsub{\calT}{pair}\rvert$ from Eq.~\eqref{eq:Tpair}, and (c)~remainder
  $\lvert\vsub{\calT}{rest}\rvert$, at the EP (black) and for $s=\pm10^{-1}$ (dashed).
  The vertical dotted line is $\re\omegaEP$.}
  \label{fig:transmission}
\end{figure*}

Figure~\ref{fig:transmission} shows the result for the Gaussian model: the greybody factor, the
pair part, and the remainder change smoothly through the EP, and
$\lvert\vsub{\calT}{pair}\rvert$ is a resonance peak near $\re\omegaEP$, with
$\lvert\vsub{\calT}{pair}\rvert=\ybfTransPairAtRes$ at $\omega M=0.365$ at the EP.

%% file: generated/tab_budget.tex
\begin{tabular}{@{}lcccccc@{}}
\toprule
 & \multicolumn{3}{c}{Gaussian model} & \multicolumn{3}{c}{$\sech^2$ model} \\
\cmidrule(lr){2-4}\cmidrule(l){5-7}
change & $\lvert\delta\vsub{E}{c}\rvert M^2$ & $\lvert\delta p\rvert$ & $\lvert\delta\vsub{\varepsilon}{EP}\rvert/\varepsilon$ & $\lvert\delta\vsub{E}{c}\rvert M^2$ & $\lvert\delta p\rvert$ & $\lvert\delta\vsub{\varepsilon}{EP}\rvert/\varepsilon$ \\
\midrule
$\theta=30^\circ$, $L=450$ & $6\times10^{-22}$ & $10^{-19}$ & $4\times10^{-21}$ & $2\times10^{-21}$ & $9\times10^{-19}$ & $7\times10^{-20}$ \\
$\theta=35^\circ$ & $2\times10^{-22}$ & $4\times10^{-20}$ & $4\times10^{-21}$ & $5\times10^{-22}$ & $3\times10^{-19}$ & $8\times10^{-21}$ \\
$\theta=44^\circ$ / $60^\circ$ & $5\times10^{-23}$ & $10^{-20}$ & $9\times10^{-22}$ & $2\times10^{-22}$ & $10^{-19}$ & $10^{-20}$ \\
$\vsub{x}{0R}+4M$ & $3\times10^{-22}$ & $6\times10^{-20}$ & $2\times10^{-21}$ & $8\times10^{-22}$ & $4\times10^{-19}$ & $3\times10^{-20}$ \\
$\vsub{x}{0L}+3M$ & $6\times10^{-24}$ & $10^{-21}$ & $6\times10^{-23}$ & $3\times10^{-24}$ & $8\times10^{-22}$ & $2\times10^{-23}$ \\
13 GLL points & $3\times10^{-20}$ & $7\times10^{-19}$ & $2\times10^{-18}$ & $2\times10^{-22}$ & $9\times10^{-20}$ & $10^{-20}$ \\
$\vsub{h}{core}=0.5M$ & $3\times10^{-20}$ & $7\times10^{-19}$ & $2\times10^{-18}$ & $6\times10^{-22}$ & $3\times10^{-19}$ & $2\times10^{-20}$ \\
$L=450M$ & $8\times10^{-37}$ & $10^{-32}$ & $4\times10^{-34}$ & $2\times10^{-35}$ & $10^{-33}$ & $3\times10^{-33}$ \\
$h_{\max}=3M$ & $7\times10^{-23}$ & $10^{-20}$ & $3\times10^{-22}$ & $2\times10^{-22}$ & $9\times10^{-20}$ & $10^{-20}$ \\
$\rho=0.02$ & $2\times10^{-36}$ & $8\times10^{-35}$ & $10^{-34}$ & $7\times10^{-36}$ & $2\times10^{-33}$ & $5\times10^{-34}$ \\
$\rho=0.04$, $n=128$ & $2\times10^{-36}$ & $2\times10^{-35}$ & $2\times10^{-34}$ & $8\times10^{-35}$ & $2\times10^{-33}$ & $2\times10^{-33}$ \\
center $+0.005$, $n=128$ & $3\times10^{-36}$ & $10^{-34}$ & $2\times10^{-34}$ & $10^{-35}$ & $5\times10^{-34}$ & $2\times10^{-33}$ \\
\midrule
9 GLL points & $5\times10^{-16}$ & $10^{-14}$ & $3\times10^{-14}$ & $8\times10^{-17}$ & $2\times10^{-14}$ & $4\times10^{-15}$ \\
$n=64$ nodes & $10^{-34}$ & $6\times10^{-34}$ & $2\times10^{-33}$ & $2\times10^{-33}$ & $4\times10^{-32}$ & $10^{-31}$ \\
$n=32$ nodes & $4\times10^{-17}$ & $9\times10^{-17}$ & $7\times10^{-16}$ & $5\times10^{-17}$ & $6\times10^{-16}$ & $3\times10^{-16}$ \\
\midrule
Float64 rounding & $3\times10^{-13}$ & $10^{-11}$ & $2\times10^{-11}$ & $10^{-12}$ & $10^{-10}$ & $3\times10^{-10}$ \\
\bottomrule
\end{tabular}

%% file: generated/tab_bits.tex
\begin{tabular}{@{}lcccccc@{}}
\toprule
 & \multicolumn{3}{c}{Gaussian model (target $3\times10^{-11}$)} & \multicolumn{3}{c}{$\sech^2$ model (target $10^{-10}$)} \\
\cmidrule(lr){2-4}\cmidrule(l){5-7}
$s$ & $\lvert\Delta\rvert M^2$ & $2{\times}2$ split & RQI & $\lvert\Delta\rvert M^2$ & $2{\times}2$ split & RQI \\
\midrule
$10^{-1}$ & $8\times10^{-3}$ & $57$ & $54$ & $5\times10^{-3}$ & $58$ & $58$ \\
$10^{-3}$ & $8\times10^{-4}$ & $63$ & $69$ & $5\times10^{-4}$ & $65$ & $69$ \\
$10^{-5}$ & $8\times10^{-5}$ & $70$ & $79$ & $5\times10^{-5}$ & $69$ & $79$ \\
$10^{-7}$ & $8\times10^{-6}$ & $76$ & $88$ & $5\times10^{-6}$ & $78$ & $89$ \\
$10^{-9}$ & $8\times10^{-7}$ & $82$ & $99$ & $5\times10^{-7}$ & $85$ & $101$ \\
$10^{-11}$ & $8\times10^{-8}$ & $90$ & $109$ & $5\times10^{-8}$ & $90$ & $106$ \\
$10^{-13}$ & $8\times10^{-9}$ & $97$ & $118$ & $5\times10^{-9}$ & $98$ & $118$ \\
\midrule
bits per decade of $\lvert\Delta\rvert$ & & 6.7 & 10.2 & & 6.6 & 9.7 \\
\bottomrule
\end{tabular}

%% file: generated/tab_excitation_hp.tex
\begin{tabular}{@{}lll@{}}
\toprule
 & Gaussian model & $\sech^2$ model \\
\midrule
$\vsub{B}{sum}$ & $0.059928248458 - 0.068031650248\,\rmi$ & $0.066399329187 - 0.030324453504\,\rmi$ \\
$\vsub{B}{gap}M$ & $-0.002685690840 + 0.019081127159\,\rmi$ & $-0.000823927053 + 0.011170652120\,\rmi$ \\
$b$ & $-0.266771044811 + 0.074211012461\,\rmi$ & $-0.141137235241 + 0.141304128686\,\rmi$ \\
$\beta_{-1}$ & $-0.068031650248 - 0.059928248458\,\rmi$ & $-0.030324453504 - 0.066399329187\,\rmi$ \\
$\beta_{-2}M$ & $0.009540563580 + 0.001342845420\,\rmi$ & $0.005585326060 + 0.000411963527\,\rmi$ \\
\midrule
$D_0^\infty$ & $0.224231615208 + 0.089548072535\,\rmi$ & $0.231383363326 + 0.123874255328\,\rmi$ \\
$D_1^\infty M$ & $0.024973041367 + 0.008346550179\,\rmi$ & $0.015679883971 + 0.005217080302\,\rmi$ \\
\midrule
$u(b_P,b_K)$ & $9\times10^{-18}$ & $7\times10^{-18}$ \\
\bottomrule
\end{tabular}

%% file: main_letter.bbl
\begin{thebibliography}{85}%
\makeatletter
\providecommand \@ifxundefined [1]{%
 \@ifx{#1\undefined}
}%
\providecommand \@ifnum [1]{%
 \ifnum #1\expandafter \@firstoftwo
 \else \expandafter \@secondoftwo
 \fi
}%
\providecommand \@ifx [1]{%
 \ifx #1\expandafter \@firstoftwo
 \else \expandafter \@secondoftwo
 \fi
}%
\providecommand \natexlab [1]{#1}%
\providecommand \enquote  [1]{``#1''}%
\providecommand \bibnamefont  [1]{#1}%
\providecommand \bibfnamefont [1]{#1}%
\providecommand \citenamefont [1]{#1}%
\providecommand \href@noop [0]{\@secondoftwo}%
\providecommand \href [0]{\begingroup \@sanitize@url \@href}%
\providecommand \@href[1]{\@@startlink{#1}\@@href}%
\providecommand \@@href[1]{\endgroup#1\@@endlink}%
\providecommand \@sanitize@url [0]{\catcode `\\12\catcode `\$12\catcode `\&12\catcode `\#12\catcode `\^12\catcode `\_12\catcode `\%12\relax}%
\providecommand \@@startlink[1]{}%
\providecommand \@@endlink[0]{}%
\providecommand \url  [0]{\begingroup\@sanitize@url \@url }%
\providecommand \@url [1]{\endgroup\@href {#1}{\urlprefix }}%
\providecommand \urlprefix  [0]{URL }%
\providecommand \Eprint [0]{\href }%
\providecommand \doibase [0]{https://doi.org/}%
\providecommand \selectlanguage [0]{\@gobble}%
\providecommand \bibinfo  [0]{\@secondoftwo}%
\providecommand \bibfield  [0]{\@secondoftwo}%
\providecommand \translation [1]{[#1]}%
\providecommand \BibitemOpen [0]{}%
\providecommand \bibitemStop [0]{}%
\providecommand \bibitemNoStop [0]{.\EOS\space}%
\providecommand \EOS [0]{\spacefactor3000\relax}%
\providecommand \BibitemShut  [1]{\csname bibitem#1\endcsname}%
\let\auto@bib@innerbib\@empty
\bibitem [{\citenamefont {Kokkotas}\ and\ \citenamefont {Schmidt}(1999)}]{Kokkotas:1999bd}%
  \BibitemOpen
  \bibfield  {author} {\bibinfo {author} {\bibfnamefont {K.~D.}\ \bibnamefont {Kokkotas}}\ and\ \bibinfo {author} {\bibfnamefont {B.~G.}\ \bibnamefont {Schmidt}},\ }\href@noop {} {\bibfield  {journal} {\bibinfo  {journal} {Living Rev. Rel.}\ }\textbf {\bibinfo {volume} {2}},\ \bibinfo {pages} {2} (\bibinfo {year} {1999})},\ \Eprint {https://arxiv.org/abs/gr-qc/9909058} {arXiv:gr-qc/9909058} \BibitemShut {NoStop}%
\bibitem [{\citenamefont {Nollert}(1999)}]{Nollert:1999ji}%
  \BibitemOpen
  \bibfield  {author} {\bibinfo {author} {\bibfnamefont {H.-P.}\ \bibnamefont {Nollert}},\ }\href@noop {} {\bibfield  {journal} {\bibinfo  {journal} {Class. Quant. Grav.}\ }\textbf {\bibinfo {volume} {16}},\ \bibinfo {pages} {R159} (\bibinfo {year} {1999})}\BibitemShut {NoStop}%
\bibitem [{\citenamefont {Berti}\ \emph {et~al.}(2009)\citenamefont {Berti}, \citenamefont {Cardoso},\ and\ \citenamefont {Starinets}}]{Berti:2009kk}%
  \BibitemOpen
  \bibfield  {author} {\bibinfo {author} {\bibfnamefont {E.}~\bibnamefont {Berti}}, \bibinfo {author} {\bibfnamefont {V.}~\bibnamefont {Cardoso}},\ and\ \bibinfo {author} {\bibfnamefont {A.~O.}\ \bibnamefont {Starinets}},\ }\href@noop {} {\bibfield  {journal} {\bibinfo  {journal} {Class. Quant. Grav.}\ }\textbf {\bibinfo {volume} {26}},\ \bibinfo {pages} {163001} (\bibinfo {year} {2009})},\ \Eprint {https://arxiv.org/abs/0905.2975} {arXiv:0905.2975} \BibitemShut {NoStop}%
\bibitem [{\citenamefont {Jaramillo}\ \emph {et~al.}(2021)\citenamefont {Jaramillo}, \citenamefont {Panosso~Macedo},\ and\ \citenamefont {Al~Sheikh}}]{Jaramillo:2020tuu}%
  \BibitemOpen
  \bibfield  {author} {\bibinfo {author} {\bibfnamefont {J.~L.}\ \bibnamefont {Jaramillo}}, \bibinfo {author} {\bibfnamefont {R.}~\bibnamefont {Panosso~Macedo}},\ and\ \bibinfo {author} {\bibfnamefont {L.}~\bibnamefont {Al~Sheikh}},\ }\href@noop {} {\bibfield  {journal} {\bibinfo  {journal} {Phys. Rev. X}\ }\textbf {\bibinfo {volume} {11}},\ \bibinfo {pages} {031003} (\bibinfo {year} {2021})},\ \Eprint {https://arxiv.org/abs/2004.06434} {arXiv:2004.06434} \BibitemShut {NoStop}%
\bibitem [{\citenamefont {Cheung}\ \emph {et~al.}(2022)\citenamefont {Cheung}, \citenamefont {Destounis}, \citenamefont {Panosso~Macedo}, \citenamefont {Berti},\ and\ \citenamefont {Cardoso}}]{Cheung:2021bol}%
  \BibitemOpen
  \bibfield  {author} {\bibinfo {author} {\bibfnamefont {M.~H.-Y.}\ \bibnamefont {Cheung}}, \bibinfo {author} {\bibfnamefont {K.}~\bibnamefont {Destounis}}, \bibinfo {author} {\bibfnamefont {R.}~\bibnamefont {Panosso~Macedo}}, \bibinfo {author} {\bibfnamefont {E.}~\bibnamefont {Berti}},\ and\ \bibinfo {author} {\bibfnamefont {V.}~\bibnamefont {Cardoso}},\ }\href@noop {} {\bibfield  {journal} {\bibinfo  {journal} {Phys. Rev. Lett.}\ }\textbf {\bibinfo {volume} {128}},\ \bibinfo {pages} {111103} (\bibinfo {year} {2022})},\ \Eprint {https://arxiv.org/abs/2111.05415} {arXiv:2111.05415} \BibitemShut {NoStop}%
\bibitem [{\citenamefont {Kato}(1995)}]{Kato:1995}%
  \BibitemOpen
  \bibfield  {author} {\bibinfo {author} {\bibfnamefont {T.}~\bibnamefont {Kato}},\ }\href@noop {} {\emph {\bibinfo {title} {{Perturbation Theory for Linear Operators}}}}\ (\bibinfo  {publisher} {Springer},\ \bibinfo {address} {Berlin},\ \bibinfo {year} {1995})\ \bibinfo {note} {reprint of the 1980 edition}\BibitemShut {NoStop}%
\bibitem [{\citenamefont {Heiss}(2012)}]{Heiss:2012dx}%
  \BibitemOpen
  \bibfield  {author} {\bibinfo {author} {\bibfnamefont {W.~D.}\ \bibnamefont {Heiss}},\ }\href@noop {} {\bibfield  {journal} {\bibinfo  {journal} {J. Phys. A}\ }\textbf {\bibinfo {volume} {45}},\ \bibinfo {pages} {444016} (\bibinfo {year} {2012})},\ \Eprint {https://arxiv.org/abs/1210.7536} {arXiv:1210.7536} \BibitemShut {NoStop}%
\bibitem [{\citenamefont {Moiseyev}(2011)}]{Moiseyev:2011}%
  \BibitemOpen
  \bibfield  {author} {\bibinfo {author} {\bibfnamefont {N.}~\bibnamefont {Moiseyev}},\ }\href@noop {} {\emph {\bibinfo {title} {{Non-Hermitian Quantum Mechanics}}}}\ (\bibinfo  {publisher} {Cambridge University Press},\ \bibinfo {year} {2011})\BibitemShut {NoStop}%
\bibitem [{\citenamefont {Leaver}(1986)}]{Leaver:1986gd}%
  \BibitemOpen
  \bibfield  {author} {\bibinfo {author} {\bibfnamefont {E.~W.}\ \bibnamefont {Leaver}},\ }\href@noop {} {\bibfield  {journal} {\bibinfo  {journal} {Phys. Rev. D}\ }\textbf {\bibinfo {volume} {34}},\ \bibinfo {pages} {384} (\bibinfo {year} {1986})}\BibitemShut {NoStop}%
\bibitem [{\citenamefont {Sun}\ and\ \citenamefont {Price}(1988)}]{Sun:1988tz}%
  \BibitemOpen
  \bibfield  {author} {\bibinfo {author} {\bibfnamefont {Y.}~\bibnamefont {Sun}}\ and\ \bibinfo {author} {\bibfnamefont {R.~H.}\ \bibnamefont {Price}},\ }\href@noop {} {\bibfield  {journal} {\bibinfo  {journal} {Phys. Rev. D}\ }\textbf {\bibinfo {volume} {38}},\ \bibinfo {pages} {1040} (\bibinfo {year} {1988})}\BibitemShut {NoStop}%
\bibitem [{\citenamefont {Andersson}(1997)}]{Andersson:1996cm}%
  \BibitemOpen
  \bibfield  {author} {\bibinfo {author} {\bibfnamefont {N.}~\bibnamefont {Andersson}},\ }\href@noop {} {\bibfield  {journal} {\bibinfo  {journal} {Phys. Rev. D}\ }\textbf {\bibinfo {volume} {55}},\ \bibinfo {pages} {468} (\bibinfo {year} {1997})},\ \Eprint {https://arxiv.org/abs/gr-qc/9607064} {arXiv:gr-qc/9607064} \BibitemShut {NoStop}%
\bibitem [{\citenamefont {Nollert}\ and\ \citenamefont {Price}(1999)}]{Nollert:1998ys}%
  \BibitemOpen
  \bibfield  {author} {\bibinfo {author} {\bibfnamefont {H.-P.}\ \bibnamefont {Nollert}}\ and\ \bibinfo {author} {\bibfnamefont {R.~H.}\ \bibnamefont {Price}},\ }\href@noop {} {\bibfield  {journal} {\bibinfo  {journal} {J. Math. Phys.}\ }\textbf {\bibinfo {volume} {40}},\ \bibinfo {pages} {980} (\bibinfo {year} {1999})},\ \Eprint {https://arxiv.org/abs/gr-qc/9810074} {arXiv:gr-qc/9810074} \BibitemShut {NoStop}%
\bibitem [{\citenamefont {Berti}\ and\ \citenamefont {Cardoso}(2006)}]{Berti:2006wq}%
  \BibitemOpen
  \bibfield  {author} {\bibinfo {author} {\bibfnamefont {E.}~\bibnamefont {Berti}}\ and\ \bibinfo {author} {\bibfnamefont {V.}~\bibnamefont {Cardoso}},\ }\href@noop {} {\bibfield  {journal} {\bibinfo  {journal} {Phys. Rev. D}\ }\textbf {\bibinfo {volume} {74}},\ \bibinfo {pages} {104020} (\bibinfo {year} {2006})},\ \Eprint {https://arxiv.org/abs/gr-qc/0605118} {arXiv:gr-qc/0605118} \BibitemShut {NoStop}%
\bibitem [{\citenamefont {Zhang}\ \emph {et~al.}(2013)\citenamefont {Zhang}, \citenamefont {Berti},\ and\ \citenamefont {Cardoso}}]{Zhang:2013ksa}%
  \BibitemOpen
  \bibfield  {author} {\bibinfo {author} {\bibfnamefont {Z.}~\bibnamefont {Zhang}}, \bibinfo {author} {\bibfnamefont {E.}~\bibnamefont {Berti}},\ and\ \bibinfo {author} {\bibfnamefont {V.}~\bibnamefont {Cardoso}},\ }\href@noop {} {\bibfield  {journal} {\bibinfo  {journal} {Phys. Rev. D}\ }\textbf {\bibinfo {volume} {88}},\ \bibinfo {pages} {044018} (\bibinfo {year} {2013})},\ \Eprint {https://arxiv.org/abs/1305.4306} {arXiv:1305.4306 [gr-qc]} \BibitemShut {NoStop}%
\bibitem [{\citenamefont {Yang}\ \emph {et~al.}(2025)\citenamefont {Yang}, \citenamefont {Berti},\ and\ \citenamefont {Franchini}}]{Yang:2025bhqnmres}%
  \BibitemOpen
  \bibfield  {author} {\bibinfo {author} {\bibfnamefont {Y.}~\bibnamefont {Yang}}, \bibinfo {author} {\bibfnamefont {E.}~\bibnamefont {Berti}},\ and\ \bibinfo {author} {\bibfnamefont {N.}~\bibnamefont {Franchini}},\ }\href@noop {} {\bibfield  {journal} {\bibinfo  {journal} {Phys. Rev. Lett.}\ }\textbf {\bibinfo {volume} {135}},\ \bibinfo {pages} {201401} (\bibinfo {year} {2025})},\ \Eprint {https://arxiv.org/abs/2504.06072} {arXiv:2504.06072 [gr-qc]} \BibitemShut {NoStop}%
\bibitem [{\citenamefont {Panosso~Macedo}\ \emph {et~al.}(2026)\citenamefont {Panosso~Macedo}, \citenamefont {Katagiri}, \citenamefont {Kubota},\ and\ \citenamefont {Motohashi}}]{PanossoMacedo:2025ep}%
  \BibitemOpen
  \bibfield  {author} {\bibinfo {author} {\bibfnamefont {R.}~\bibnamefont {Panosso~Macedo}}, \bibinfo {author} {\bibfnamefont {T.}~\bibnamefont {Katagiri}}, \bibinfo {author} {\bibfnamefont {K.-i.}\ \bibnamefont {Kubota}},\ and\ \bibinfo {author} {\bibfnamefont {H.}~\bibnamefont {Motohashi}},\ }\href {https://doi.org/10.1103/5w5d-kr25} {\bibfield  {journal} {\bibinfo  {journal} {Phys. Rev. D}\ }\textbf {\bibinfo {volume} {113}},\ \bibinfo {pages} {L121504} (\bibinfo {year} {2026})},\ \Eprint {https://arxiv.org/abs/2512.02110} {arXiv:2512.02110 [gr-qc]} \BibitemShut {NoStop}%
\bibitem [{\citenamefont {Ould El~Hadj}\ and\ \citenamefont {Dolan}(2026)}]{OuldElHadj:2026princess}%
  \BibitemOpen
  \bibfield  {author} {\bibinfo {author} {\bibfnamefont {M.}~\bibnamefont {Ould El~Hadj}}\ and\ \bibinfo {author} {\bibfnamefont {S.~R.}\ \bibnamefont {Dolan}},\ }\href@noop {} {\bibinfo {title} {{Exceptional points of the Schwarzschild spectrum under local potential perturbation: The Princess and the Pea}}} (\bibinfo {year} {2026}),\ \Eprint {https://arxiv.org/abs/2608.16283} {arXiv:2608.16283 [gr-qc]} \BibitemShut {NoStop}%
\bibitem [{\citenamefont {Motohashi}(2025)}]{Motohashi:2024resonant}%
  \BibitemOpen
  \bibfield  {author} {\bibinfo {author} {\bibfnamefont {H.}~\bibnamefont {Motohashi}},\ }\href@noop {} {\bibfield  {journal} {\bibinfo  {journal} {Phys. Rev. Lett.}\ }\textbf {\bibinfo {volume} {134}},\ \bibinfo {pages} {141401} (\bibinfo {year} {2025})},\ \Eprint {https://arxiv.org/abs/2407.15191} {arXiv:2407.15191 [gr-qc]} \BibitemShut {NoStop}%
\bibitem [{\citenamefont {Zhou}(2026)}]{Zhou:2026residues}%
  \BibitemOpen
  \bibfield  {author} {\bibinfo {author} {\bibfnamefont {Y.}~\bibnamefont {Zhou}},\ }\href {https://doi.org/10.1140/epjc/s10052-026-16632-w} {\bibfield  {journal} {\bibinfo  {journal} {Eur. Phys. J. C}\ }\textbf {\bibinfo {volume} {86}},\ \bibinfo {pages} {1371} (\bibinfo {year} {2026})},\ \Eprint {https://arxiv.org/abs/2604.07400} {arXiv:2604.07400 [gr-qc]} \BibitemShut {NoStop}%
\bibitem [{\citenamefont {Takahashi}\ \emph {et~al.}(2025)\citenamefont {Takahashi}, \citenamefont {Motohashi},\ and\ \citenamefont {Takahashi}}]{Takahashi:2025coupled}%
  \BibitemOpen
  \bibfield  {author} {\bibinfo {author} {\bibfnamefont {T.}~\bibnamefont {Takahashi}}, \bibinfo {author} {\bibfnamefont {H.}~\bibnamefont {Motohashi}},\ and\ \bibinfo {author} {\bibfnamefont {K.}~\bibnamefont {Takahashi}},\ }\href {https://doi.org/10.1103/59tb-2x9r} {\bibfield  {journal} {\bibinfo  {journal} {Phys. Rev. D}\ }\textbf {\bibinfo {volume} {112}},\ \bibinfo {pages} {064006} (\bibinfo {year} {2025})},\ \Eprint {https://arxiv.org/abs/2505.03883} {arXiv:2505.03883 [gr-qc]} \BibitemShut {NoStop}%
\bibitem [{\citenamefont {Kubota}\ and\ \citenamefont {Motohashi}(2026{\natexlab{a}})}]{Kubota:2026poleskipping}%
  \BibitemOpen
  \bibfield  {author} {\bibinfo {author} {\bibfnamefont {K.-i.}\ \bibnamefont {Kubota}}\ and\ \bibinfo {author} {\bibfnamefont {H.}~\bibnamefont {Motohashi}},\ }\href {https://doi.org/10.1103/29n2-dsmr} {\bibfield  {journal} {\bibinfo  {journal} {Phys. Rev. D}\ }\textbf {\bibinfo {volume} {114}},\ \bibinfo {pages} {L081502} (\bibinfo {year} {2026}{\natexlab{a}})},\ \Eprint {https://arxiv.org/abs/2605.17840} {arXiv:2605.17840 [gr-qc]} \BibitemShut {NoStop}%
\bibitem [{\citenamefont {Motohashi}\ and\ \citenamefont {Suichi}(2026)}]{Motohashi:2026polestructure}%
  \BibitemOpen
  \bibfield  {author} {\bibinfo {author} {\bibfnamefont {H.}~\bibnamefont {Motohashi}}\ and\ \bibinfo {author} {\bibfnamefont {Y.}~\bibnamefont {Suichi}},\ }\href@noop {} {\bibfield  {journal} {\bibinfo  {journal} {Phys. Rev. D}\ }\textbf {\bibinfo {volume} {114}},\ \bibinfo {pages} {044022} (\bibinfo {year} {2026})},\ \Eprint {https://arxiv.org/abs/2605.01964} {arXiv:2605.01964 [gr-qc]} \BibitemShut {NoStop}%
\bibitem [{\citenamefont {Rossi}\ \emph {et~al.}(2026)\citenamefont {Rossi}, \citenamefont {Oshita}, \citenamefont {Gualtieri},\ and\ \citenamefont {Berti}}]{Rossi:2026kds}%
  \BibitemOpen
  \bibfield  {author} {\bibinfo {author} {\bibfnamefont {D.}~\bibnamefont {Rossi}}, \bibinfo {author} {\bibfnamefont {N.}~\bibnamefont {Oshita}}, \bibinfo {author} {\bibfnamefont {L.}~\bibnamefont {Gualtieri}},\ and\ \bibinfo {author} {\bibfnamefont {E.}~\bibnamefont {Berti}},\ }\href@noop {} {\bibinfo {title} {{Excitation factors and exceptional points of Kerr-de Sitter quasinormal modes}}} (\bibinfo {year} {2026}),\ \Eprint {https://arxiv.org/abs/2609.03009} {arXiv:2609.03009 [gr-qc]} \BibitemShut {NoStop}%
\bibitem [{\citenamefont {Zhao}\ and\ \citenamefont {Zi}(2026)}]{Zhao:2026kn}%
  \BibitemOpen
  \bibfield  {author} {\bibinfo {author} {\bibfnamefont {J.-K.}\ \bibnamefont {Zhao}}\ and\ \bibinfo {author} {\bibfnamefont {T.}~\bibnamefont {Zi}},\ }\href@noop {} {\bibinfo {title} {{Excitation factors and exceptional points of Kerr-Newman quasinormal modes}}} (\bibinfo {year} {2026}),\ \Eprint {https://arxiv.org/abs/2611.05201} {arXiv:2611.05201 [gr-qc]} \BibitemShut {NoStop}%
\bibitem [{\citenamefont {Oshita}\ \emph {et~al.}(2025)\citenamefont {Oshita}, \citenamefont {Berti},\ and\ \citenamefont {Cardoso}}]{Oshita:2025unstablechords}%
  \BibitemOpen
  \bibfield  {author} {\bibinfo {author} {\bibfnamefont {N.}~\bibnamefont {Oshita}}, \bibinfo {author} {\bibfnamefont {E.}~\bibnamefont {Berti}},\ and\ \bibinfo {author} {\bibfnamefont {V.}~\bibnamefont {Cardoso}},\ }\href {https://doi.org/10.1103/ht2n-vvvh} {\bibfield  {journal} {\bibinfo  {journal} {Phys. Rev. Lett.}\ }\textbf {\bibinfo {volume} {135}},\ \bibinfo {pages} {031401} (\bibinfo {year} {2025})},\ \Eprint {https://arxiv.org/abs/2503.21276} {arXiv:2503.21276 [gr-qc]} \BibitemShut {NoStop}%
\bibitem [{\citenamefont {Destounis}(2026{\natexlab{a}})}]{Destounis:2026ringdownEP}%
  \BibitemOpen
  \bibfield  {author} {\bibinfo {author} {\bibfnamefont {K.}~\bibnamefont {Destounis}},\ }\href@noop {} {\bibinfo {title} {{Black-hole ringdown at an exceptional point}}} (\bibinfo {year} {2026}{\natexlab{a}}),\ \Eprint {https://arxiv.org/abs/2611.10661} {arXiv:2611.10661 [gr-qc]} \BibitemShut {NoStop}%
\bibitem [{\citenamefont {Liu}\ and\ \citenamefont {Wu}(2026)}]{Liu:2026plunge}%
  \BibitemOpen
  \bibfield  {author} {\bibinfo {author} {\bibfnamefont {X.-Y.}\ \bibnamefont {Liu}}\ and\ \bibinfo {author} {\bibfnamefont {L.-B.}\ \bibnamefont {Wu}},\ }\href@noop {} {\bibinfo {title} {{Exceptional point excitation by a plunging particle}}} (\bibinfo {year} {2026}),\ \Eprint {https://arxiv.org/abs/2611.16390} {arXiv:2611.16390 [gr-qc]} \BibitemShut {NoStop}%
\bibitem [{\citenamefont {Zhang}\ \emph {et~al.}(2026{\natexlab{a}})\citenamefont {Zhang}, \citenamefont {Wang}, \citenamefont {Wang}, \citenamefont {Wang}, \citenamefont {Zhang}, \citenamefont {Zhang},\ and\ \citenamefont {Zou}}]{Zhang:2026rastall}%
  \BibitemOpen
  \bibfield  {author} {\bibinfo {author} {\bibfnamefont {M.}~\bibnamefont {Zhang}}, \bibinfo {author} {\bibfnamefont {X.-M.}\ \bibnamefont {Wang}}, \bibinfo {author} {\bibfnamefont {Y.-N.}\ \bibnamefont {Wang}}, \bibinfo {author} {\bibfnamefont {M.}~\bibnamefont {Wang}}, \bibinfo {author} {\bibfnamefont {L.}~\bibnamefont {Zhang}}, \bibinfo {author} {\bibfnamefont {X.}~\bibnamefont {Zhang}},\ and\ \bibinfo {author} {\bibfnamefont {D.-C.}\ \bibnamefont {Zou}},\ }\href@noop {} {\bibinfo {title} {{Exceptional Points in Scalar Quasinormal Modes of Rastall String-Fluid Black Holes}}} (\bibinfo {year} {2026}{\natexlab{a}}),\ \Eprint {https://arxiv.org/abs/2611.11366} {arXiv:2611.11366 [gr-qc]} \BibitemShut {NoStop}%
\bibitem [{\citenamefont {Cavalcante}\ \emph {et~al.}(2024)\citenamefont {Cavalcante}, \citenamefont {Richartz},\ and\ \citenamefont {Carneiro~da Cunha}}]{Cavalcante:2024hysteresis}%
  \BibitemOpen
  \bibfield  {author} {\bibinfo {author} {\bibfnamefont {J.~P.}\ \bibnamefont {Cavalcante}}, \bibinfo {author} {\bibfnamefont {M.}~\bibnamefont {Richartz}},\ and\ \bibinfo {author} {\bibfnamefont {B.}~\bibnamefont {Carneiro~da Cunha}},\ }\href@noop {} {\bibfield  {journal} {\bibinfo  {journal} {Phys. Rev. Lett.}\ }\textbf {\bibinfo {volume} {133}},\ \bibinfo {pages} {261401} (\bibinfo {year} {2024})},\ \Eprint {https://arxiv.org/abs/2407.20850} {arXiv:2407.20850 [gr-qc]} \BibitemShut {NoStop}%
\bibitem [{\citenamefont {Cavalcante}\ \emph {et~al.}(2026)\citenamefont {Cavalcante}, \citenamefont {Richartz},\ and\ \citenamefont {Carneiro~da Cunha}}]{Cavalcante:2026ergodic}%
  \BibitemOpen
  \bibfield  {author} {\bibinfo {author} {\bibfnamefont {J.~P.}\ \bibnamefont {Cavalcante}}, \bibinfo {author} {\bibfnamefont {M.}~\bibnamefont {Richartz}},\ and\ \bibinfo {author} {\bibfnamefont {B.}~\bibnamefont {Carneiro~da Cunha}},\ }\href {https://doi.org/10.1103/mssm-ws7d} {\bibfield  {journal} {\bibinfo  {journal} {Phys. Rev. D}\ }\textbf {\bibinfo {volume} {113}},\ \bibinfo {pages} {L101504} (\bibinfo {year} {2026})},\ \Eprint {https://arxiv.org/abs/2511.16640} {arXiv:2511.16640 [gr-qc]} \BibitemShut {NoStop}%
\bibitem [{\citenamefont {Cavalcante}\ and\ \citenamefont {Richartz}(2026)}]{Cavalcante:2026knlines}%
  \BibitemOpen
  \bibfield  {author} {\bibinfo {author} {\bibfnamefont {J.~P.}\ \bibnamefont {Cavalcante}}\ and\ \bibinfo {author} {\bibfnamefont {M.}~\bibnamefont {Richartz}},\ }\href@noop {} {\bibinfo {title} {{Exceptional lines in the Kerr-Newman black hole spectrum}}} (\bibinfo {year} {2026}),\ \Eprint {https://arxiv.org/abs/2607.09878} {arXiv:2607.09878 [gr-qc]} \BibitemShut {NoStop}%
\bibitem [{\citenamefont {Arcos}\ \emph {et~al.}(2026)\citenamefont {Arcos}, \citenamefont {P{\'e}rez},\ and\ \citenamefont {Sopuerta}}]{Arcos:2026kn}%
  \BibitemOpen
  \bibfield  {author} {\bibinfo {author} {\bibfnamefont {M.~M.}\ \bibnamefont {Arcos}}, \bibinfo {author} {\bibfnamefont {A.~T.}\ \bibnamefont {P{\'e}rez}},\ and\ \bibinfo {author} {\bibfnamefont {C.~F.}\ \bibnamefont {Sopuerta}},\ }\href@noop {} {\bibinfo {title} {{Exceptional points and hysteresis in Kerr-Newman quasinormal modes}}} (\bibinfo {year} {2026}),\ \Eprint {https://arxiv.org/abs/2610.30049} {arXiv:2610.30049 [gr-qc]} \BibitemShut {NoStop}%
\bibitem [{\citenamefont {Destounis}(2026{\natexlab{b}})}]{Destounis:2026knpseudospectra}%
  \BibitemOpen
  \bibfield  {author} {\bibinfo {author} {\bibfnamefont {K.}~\bibnamefont {Destounis}},\ }\bibfield  {journal} {\bibinfo  {journal} {Phys. Rev. D}\ }\href {https://doi.org/10.1103/c3f9-pdk4} {10.1103/c3f9-pdk4} (\bibinfo {year} {2026}{\natexlab{b}}),\ \Eprint {https://arxiv.org/abs/2610.40323} {arXiv:2610.40323 [gr-qc]} \BibitemShut {NoStop}%
\bibitem [{\citenamefont {Xavier}\ \emph {et~al.}(2026)\citenamefont {Xavier}, \citenamefont {Cavalcante}, \citenamefont {Vita},\ and\ \citenamefont {Richartz}}]{Xavier:2026kerrsen}%
  \BibitemOpen
  \bibfield  {author} {\bibinfo {author} {\bibfnamefont {S.~V. M. C.~B.}\ \bibnamefont {Xavier}}, \bibinfo {author} {\bibfnamefont {J.~P.}\ \bibnamefont {Cavalcante}}, \bibinfo {author} {\bibfnamefont {E.~B.}\ \bibnamefont {Vita}},\ and\ \bibinfo {author} {\bibfnamefont {M.}~\bibnamefont {Richartz}},\ }\href@noop {} {\bibinfo {title} {{Degeneracies in the quasinormal mode spectrum of the Kerr-Sen black hole}}} (\bibinfo {year} {2026}),\ \Eprint {https://arxiv.org/abs/2611.15932} {arXiv:2611.15932 [gr-qc]} \BibitemShut {NoStop}%
\bibitem [{\citenamefont {Cheng}\ \emph {et~al.}(2026)\citenamefont {Cheng}, \citenamefont {Guo}, \citenamefont {Li}, \citenamefont {Tao},\ and\ \citenamefont {Wang}}]{Cheng:2026hairyep}%
  \BibitemOpen
  \bibfield  {author} {\bibinfo {author} {\bibfnamefont {L.}~\bibnamefont {Cheng}}, \bibinfo {author} {\bibfnamefont {X.}~\bibnamefont {Guo}}, \bibinfo {author} {\bibfnamefont {Y.}~\bibnamefont {Li}}, \bibinfo {author} {\bibfnamefont {J.}~\bibnamefont {Tao}},\ and\ \bibinfo {author} {\bibfnamefont {P.}~\bibnamefont {Wang}},\ }\bibfield  {journal} {\bibinfo  {journal} {Chin. Phys. C}\ }\href {https://doi.org/10.1088/1674-1137/aeb2b6} {10.1088/1674-1137/aeb2b6} (\bibinfo {year} {2026}),\ \Eprint {https://arxiv.org/abs/2603.22261} {arXiv:2603.22261 [gr-qc]} \BibitemShut {NoStop}%
\bibitem [{\citenamefont {Zi}(2026)}]{Zi:2026halo}%
  \BibitemOpen
  \bibfield  {author} {\bibinfo {author} {\bibfnamefont {T.}~\bibnamefont {Zi}},\ }\href@noop {} {\bibinfo {title} {{Massive scalar quasinormal modes and exceptional points of rotating black holes in dark matter halos}}} (\bibinfo {year} {2026}),\ \Eprint {https://arxiv.org/abs/2612.24536} {arXiv:2612.24536 [gr-qc]} \BibitemShut {NoStop}%
\bibitem [{\citenamefont {Cao}\ \emph {et~al.}(2026)\citenamefont {Cao}, \citenamefont {Ji}, \citenamefont {Wu},\ and\ \citenamefont {Zhou}}]{Cao:2026exceptionalline}%
  \BibitemOpen
  \bibfield  {author} {\bibinfo {author} {\bibfnamefont {L.-M.}\ \bibnamefont {Cao}}, \bibinfo {author} {\bibfnamefont {M.-F.}\ \bibnamefont {Ji}}, \bibinfo {author} {\bibfnamefont {L.-B.}\ \bibnamefont {Wu}},\ and\ \bibinfo {author} {\bibfnamefont {Y.-S.}\ \bibnamefont {Zhou}},\ }\href@noop {} {\bibfield  {journal} {\bibinfo  {journal} {Phys. Rev. D}\ }\textbf {\bibinfo {volume} {114}},\ \bibinfo {pages} {084040} (\bibinfo {year} {2026})},\ \Eprint {https://arxiv.org/abs/2511.17067} {arXiv:2511.17067 [gr-qc]} \BibitemShut {NoStop}%
\bibitem [{\citenamefont {Ould El~Hadj}(2026{\natexlab{a}})}]{OuldElHadj:2026isospectrality}%
  \BibitemOpen
  \bibfield  {author} {\bibinfo {author} {\bibfnamefont {M.}~\bibnamefont {Ould El~Hadj}},\ }\bibfield  {journal} {\bibinfo  {journal} {Phys. Rev. D}\ }\href {https://doi.org/10.1103/ry8p-c82l} {10.1103/ry8p-c82l} (\bibinfo {year} {2026}{\natexlab{a}}),\ \Eprint {https://arxiv.org/abs/2609.17580} {arXiv:2609.17580 [gr-qc]} \BibitemShut {NoStop}%
\bibitem [{\citenamefont {Nakamoto}\ and\ \citenamefont {Oshita}(2026)}]{Nakamoto:2026exceptionallines}%
  \BibitemOpen
  \bibfield  {author} {\bibinfo {author} {\bibfnamefont {N.}~\bibnamefont {Nakamoto}}\ and\ \bibinfo {author} {\bibfnamefont {N.}~\bibnamefont {Oshita}},\ }\href {https://doi.org/10.1103/q6q5-lmwt} {\bibfield  {journal} {\bibinfo  {journal} {Phys. Rev. D}\ }\textbf {\bibinfo {volume} {113}},\ \bibinfo {pages} {104032} (\bibinfo {year} {2026})},\ \Eprint {https://arxiv.org/abs/2601.00704} {arXiv:2601.00704 [gr-qc]} \BibitemShut {NoStop}%
\bibitem [{\citenamefont {Ould El~Hadj}(2026{\natexlab{b}})}]{OuldElHadj:2026regge}%
  \BibitemOpen
  \bibfield  {author} {\bibinfo {author} {\bibfnamefont {M.}~\bibnamefont {Ould El~Hadj}},\ }\href@noop {} {\bibinfo {title} {{Exceptional points in the Schwarzschild Regge-pole spectrum}}} (\bibinfo {year} {2026}{\natexlab{b}}),\ \Eprint {https://arxiv.org/abs/2612.03457} {arXiv:2612.03457 [gr-qc]} \BibitemShut {NoStop}%
\bibitem [{\citenamefont {Dreyer}\ \emph {et~al.}(2004)\citenamefont {Dreyer}, \citenamefont {Kelly}, \citenamefont {Krishnan}, \citenamefont {Finn}, \citenamefont {Garrison},\ and\ \citenamefont {Lopez-Aleman}}]{Dreyer:2003bv}%
  \BibitemOpen
  \bibfield  {author} {\bibinfo {author} {\bibfnamefont {O.}~\bibnamefont {Dreyer}}, \bibinfo {author} {\bibfnamefont {B.~J.}\ \bibnamefont {Kelly}}, \bibinfo {author} {\bibfnamefont {B.}~\bibnamefont {Krishnan}}, \bibinfo {author} {\bibfnamefont {L.~S.}\ \bibnamefont {Finn}}, \bibinfo {author} {\bibfnamefont {D.}~\bibnamefont {Garrison}},\ and\ \bibinfo {author} {\bibfnamefont {R.}~\bibnamefont {Lopez-Aleman}},\ }\href@noop {} {\bibfield  {journal} {\bibinfo  {journal} {Class. Quant. Grav.}\ }\textbf {\bibinfo {volume} {21}},\ \bibinfo {pages} {787} (\bibinfo {year} {2004})},\ \Eprint {https://arxiv.org/abs/gr-qc/0309007} {arXiv:gr-qc/0309007} \BibitemShut {NoStop}%
\bibitem [{\citenamefont {Berti}\ \emph {et~al.}(2026)\citenamefont {Berti}, \citenamefont {Cardoso}, \citenamefont {Carullo} \emph {et~al.}}]{Berti:2025hly}%
  \BibitemOpen
  \bibfield  {author} {\bibinfo {author} {\bibfnamefont {E.}~\bibnamefont {Berti}}, \bibinfo {author} {\bibfnamefont {V.}~\bibnamefont {Cardoso}}, \bibinfo {author} {\bibfnamefont {G.}~\bibnamefont {Carullo}}, \emph {et~al.},\ }\href@noop {} {\bibfield  {journal} {\bibinfo  {journal} {Class. Quant. Grav.}\ }\textbf {\bibinfo {volume} {43}},\ \bibinfo {pages} {123001} (\bibinfo {year} {2026})},\ \Eprint {https://arxiv.org/abs/2505.23895} {arXiv:2505.23895} \BibitemShut {NoStop}%
\bibitem [{\citenamefont {De~Luca}\ \emph {et~al.}(2026)\citenamefont {De~Luca}, \citenamefont {Iovino},\ and\ \citenamefont {Riotto}}]{DeLuca:2025uov}%
  \BibitemOpen
  \bibfield  {author} {\bibinfo {author} {\bibfnamefont {V.}~\bibnamefont {De~Luca}}, \bibinfo {author} {\bibfnamefont {A.~J.}\ \bibnamefont {Iovino}},\ and\ \bibinfo {author} {\bibfnamefont {A.}~\bibnamefont {Riotto}},\ }\href {https://doi.org/10.1103/l633-2qg7} {\bibfield  {journal} {\bibinfo  {journal} {Phys. Rev. D}\ }\textbf {\bibinfo {volume} {113}},\ \bibinfo {pages} {L041506} (\bibinfo {year} {2026})},\ \Eprint {https://arxiv.org/abs/2507.04083} {arXiv:2507.04083 [gr-qc]} \BibitemShut {NoStop}%
\bibitem [{\citenamefont {Yuan}\ \emph {et~al.}(2026)\citenamefont {Yuan}, \citenamefont {Zhong},\ and\ \citenamefont {Huang}}]{Yuan:2025bdp}%
  \BibitemOpen
  \bibfield  {author} {\bibinfo {author} {\bibfnamefont {C.}~\bibnamefont {Yuan}}, \bibinfo {author} {\bibfnamefont {Z.}~\bibnamefont {Zhong}},\ and\ \bibinfo {author} {\bibfnamefont {Q.-G.}\ \bibnamefont {Huang}},\ }\href {https://doi.org/10.1016/j.physleta.2026.131463} {\bibfield  {journal} {\bibinfo  {journal} {Phys. Lett. A}\ }\textbf {\bibinfo {volume} {577}},\ \bibinfo {pages} {131463} (\bibinfo {year} {2026})},\ \Eprint {https://arxiv.org/abs/2507.07665} {arXiv:2507.07665 [astro-ph.CO]} \BibitemShut {NoStop}%
\bibitem [{\citenamefont {Yu}\ \emph {et~al.}(2026)\citenamefont {Yu}, \citenamefont {Zhang},\ and\ \citenamefont {Cai}}]{Yu:2026vey}%
  \BibitemOpen
  \bibfield  {author} {\bibinfo {author} {\bibfnamefont {D.-H.}\ \bibnamefont {Yu}}, \bibinfo {author} {\bibfnamefont {J.-Z.}\ \bibnamefont {Zhang}},\ and\ \bibinfo {author} {\bibfnamefont {Y.}~\bibnamefont {Cai}},\ }\href {https://doi.org/10.1140/epjc/s10052-026-16026-y} {\bibfield  {journal} {\bibinfo  {journal} {Eur. Phys. J. C}\ }\textbf {\bibinfo {volume} {86}},\ \bibinfo {pages} {738} (\bibinfo {year} {2026})},\ \Eprint {https://arxiv.org/abs/2602.16292} {arXiv:2602.16292 [gr-qc]} \BibitemShut {NoStop}%
\bibitem [{\citenamefont {Wilkinson}(1965)}]{Wilkinson:1965}%
  \BibitemOpen
  \bibfield  {author} {\bibinfo {author} {\bibfnamefont {J.~H.}\ \bibnamefont {Wilkinson}},\ }\href@noop {} {\emph {\bibinfo {title} {{The Algebraic Eigenvalue Problem}}}}\ (\bibinfo  {publisher} {Clarendon Press},\ \bibinfo {address} {Oxford},\ \bibinfo {year} {1965})\BibitemShut {NoStop}%
\bibitem [{\citenamefont {Golub}\ and\ \citenamefont {Wilkinson}(1976)}]{Golub:1976}%
  \BibitemOpen
  \bibfield  {author} {\bibinfo {author} {\bibfnamefont {G.~H.}\ \bibnamefont {Golub}}\ and\ \bibinfo {author} {\bibfnamefont {J.~H.}\ \bibnamefont {Wilkinson}},\ }\href@noop {} {\bibfield  {journal} {\bibinfo  {journal} {SIAM Rev.}\ }\textbf {\bibinfo {volume} {18}},\ \bibinfo {pages} {578} (\bibinfo {year} {1976})}\BibitemShut {NoStop}%
\bibitem [{\citenamefont {K{\aa}gstr{\"o}m}\ and\ \citenamefont {Ruhe}(1980)}]{Kagstrom:1980}%
  \BibitemOpen
  \bibfield  {author} {\bibinfo {author} {\bibfnamefont {B.}~\bibnamefont {K{\aa}gstr{\"o}m}}\ and\ \bibinfo {author} {\bibfnamefont {A.}~\bibnamefont {Ruhe}},\ }\href@noop {} {\bibfield  {journal} {\bibinfo  {journal} {ACM Trans. Math. Softw.}\ }\textbf {\bibinfo {volume} {6}},\ \bibinfo {pages} {398} (\bibinfo {year} {1980})}\BibitemShut {NoStop}%
\bibitem [{\citenamefont {Stewart}\ and\ \citenamefont {Sun}(1990)}]{Stewart:1990}%
  \BibitemOpen
  \bibfield  {author} {\bibinfo {author} {\bibfnamefont {G.~W.}\ \bibnamefont {Stewart}}\ and\ \bibinfo {author} {\bibfnamefont {J.-g.}\ \bibnamefont {Sun}},\ }\href@noop {} {\emph {\bibinfo {title} {{Matrix Perturbation Theory}}}}\ (\bibinfo  {publisher} {Academic Press},\ \bibinfo {address} {Boston},\ \bibinfo {year} {1990})\BibitemShut {NoStop}%
\bibitem [{\citenamefont {Trefethen}\ and\ \citenamefont {Embree}(2005)}]{Trefethen:2005}%
  \BibitemOpen
  \bibfield  {author} {\bibinfo {author} {\bibfnamefont {L.~N.}\ \bibnamefont {Trefethen}}\ and\ \bibinfo {author} {\bibfnamefont {M.}~\bibnamefont {Embree}},\ }\href@noop {} {\emph {\bibinfo {title} {{Spectra and Pseudospectra: The Behavior of Nonnormal Matrices and Operators}}}}\ (\bibinfo  {publisher} {Princeton University Press},\ \bibinfo {year} {2005})\BibitemShut {NoStop}%
\bibitem [{\citenamefont {Kubota}\ and\ \citenamefont {Motohashi}(2026{\natexlab{b}})}]{Kubota:2025benchmark}%
  \BibitemOpen
  \bibfield  {author} {\bibinfo {author} {\bibfnamefont {K.-i.}\ \bibnamefont {Kubota}}\ and\ \bibinfo {author} {\bibfnamefont {H.}~\bibnamefont {Motohashi}},\ }\href {https://doi.org/10.1103/pwyd-nv6v} {\bibfield  {journal} {\bibinfo  {journal} {Phys. Rev. D}\ }\textbf {\bibinfo {volume} {113}},\ \bibinfo {pages} {043053} (\bibinfo {year} {2026}{\natexlab{b}})},\ \Eprint {https://arxiv.org/abs/2509.06411} {arXiv:2509.06411 [gr-qc]} \BibitemShut {NoStop}%
\bibitem [{\citenamefont {Imafuku}\ \emph {et~al.}(2026)\citenamefont {Imafuku}, \citenamefont {Oshita},\ and\ \citenamefont {Takeda}}]{Imafuku:2026detectability}%
  \BibitemOpen
  \bibfield  {author} {\bibinfo {author} {\bibfnamefont {H.}~\bibnamefont {Imafuku}}, \bibinfo {author} {\bibfnamefont {N.}~\bibnamefont {Oshita}},\ and\ \bibinfo {author} {\bibfnamefont {H.}~\bibnamefont {Takeda}},\ }\href@noop {} {\bibfield  {journal} {\bibinfo  {journal} {Phys. Rev. D}\ }\textbf {\bibinfo {volume} {114}},\ \bibinfo {pages} {064014} (\bibinfo {year} {2026})},\ \Eprint {https://arxiv.org/abs/2605.16199} {arXiv:2605.16199 [gr-qc]} \BibitemShut {NoStop}%
\bibitem [{\citenamefont {Zhang}\ \emph {et~al.}(2026{\natexlab{b}})\citenamefont {Zhang}, \citenamefont {Lan},\ and\ \citenamefont {Wang}}]{Zhang:2026identifying}%
  \BibitemOpen
  \bibfield  {author} {\bibinfo {author} {\bibfnamefont {Z.-X.}\ \bibnamefont {Zhang}}, \bibinfo {author} {\bibfnamefont {C.}~\bibnamefont {Lan}},\ and\ \bibinfo {author} {\bibfnamefont {Y.}~\bibnamefont {Wang}},\ }\href@noop {} {\bibinfo {title} {{Identifying exceptional points in black hole ringdowns}}} (\bibinfo {year} {2026}{\natexlab{b}}),\ \Eprint {https://arxiv.org/abs/2610.01416} {arXiv:2610.01416 [gr-qc]} \BibitemShut {NoStop}%
\bibitem [{\citenamefont {Morikawa}\ \emph {et~al.}(2026{\natexlab{a}})\citenamefont {Morikawa}, \citenamefont {Ogawa},\ and\ \citenamefont {Hirose}}]{Morikawa:2026fzn}%
  \BibitemOpen
  \bibfield  {author} {\bibinfo {author} {\bibfnamefont {O.}~\bibnamefont {Morikawa}}, \bibinfo {author} {\bibfnamefont {S.}~\bibnamefont {Ogawa}},\ and\ \bibinfo {author} {\bibfnamefont {T.}~\bibnamefont {Hirose}},\ }\href@noop {} {\bibinfo {title} {{Riesz--Laurent representation of black-hole scattering and sourced response at exceptional points}}} (\bibinfo {year} {2026}{\natexlab{a}}),\ \Eprint {https://arxiv.org/abs/2608.14752} {arXiv:2608.14752 [gr-qc]} \BibitemShut {NoStop}%
\bibitem [{\citenamefont {Regge}\ and\ \citenamefont {Wheeler}(1957)}]{Regge:1957td}%
  \BibitemOpen
  \bibfield  {author} {\bibinfo {author} {\bibfnamefont {T.}~\bibnamefont {Regge}}\ and\ \bibinfo {author} {\bibfnamefont {J.~A.}\ \bibnamefont {Wheeler}},\ }\href@noop {} {\bibfield  {journal} {\bibinfo  {journal} {Phys. Rev.}\ }\textbf {\bibinfo {volume} {108}},\ \bibinfo {pages} {1063} (\bibinfo {year} {1957})}\BibitemShut {NoStop}%
\bibitem [{\citenamefont {Chandrasekhar}(1983)}]{Chandrasekhar:1985kt}%
  \BibitemOpen
  \bibfield  {author} {\bibinfo {author} {\bibfnamefont {S.}~\bibnamefont {Chandrasekhar}},\ }\href@noop {} {\emph {\bibinfo {title} {{The mathematical theory of black holes}}}}\ (\bibinfo  {publisher} {Oxford University Press},\ \bibinfo {year} {1983})\BibitemShut {NoStop}%
\bibitem [{\citenamefont {Ogawa}\ \emph {et~al.}(2026{\natexlab{a}})\citenamefont {Ogawa}, \citenamefont {Hirose},\ and\ \citenamefont {Morikawa}}]{Ogawa:2026veu}%
  \BibitemOpen
  \bibfield  {author} {\bibinfo {author} {\bibfnamefont {S.}~\bibnamefont {Ogawa}}, \bibinfo {author} {\bibfnamefont {T.}~\bibnamefont {Hirose}},\ and\ \bibinfo {author} {\bibfnamefont {O.}~\bibnamefont {Morikawa}},\ }\href {https://doi.org/10.1093/ptep/ptag160} {\bibfield  {journal} {\bibinfo  {journal} {PTEP}\ }\textbf {\bibinfo {volume} {2026}},\ \bibinfo {pages} {093E03} (\bibinfo {year} {2026}{\natexlab{a}})},\ \Eprint {https://arxiv.org/abs/2604.20442} {arXiv:2604.20442 [hep-th]} \BibitemShut {NoStop}%
\bibitem [{\citenamefont {Ogawa}\ \emph {et~al.}(2026{\natexlab{b}})\citenamefont {Ogawa}, \citenamefont {Morikawa},\ and\ \citenamefont {Hirose}}]{Ogawa:2026opj}%
  \BibitemOpen
  \bibfield  {author} {\bibinfo {author} {\bibfnamefont {S.}~\bibnamefont {Ogawa}}, \bibinfo {author} {\bibfnamefont {O.}~\bibnamefont {Morikawa}},\ and\ \bibinfo {author} {\bibfnamefont {T.}~\bibnamefont {Hirose}},\ }\href@noop {} {\bibinfo {title} {{Quasinormal modes and continuum response of de Sitter black holes via complex scaling method}}} (\bibinfo {year} {2026}{\natexlab{b}}),\ \Eprint {https://arxiv.org/abs/2605.03277} {arXiv:2605.03277 [hep-th]} \BibitemShut {NoStop}%
\bibitem [{\citenamefont {Ogawa}\ \emph {et~al.}(2026{\natexlab{c}})\citenamefont {Ogawa}, \citenamefont {Hirose},\ and\ \citenamefont {Morikawa}}]{Ogawa:2026cgq}%
  \BibitemOpen
  \bibfield  {author} {\bibinfo {author} {\bibfnamefont {S.}~\bibnamefont {Ogawa}}, \bibinfo {author} {\bibfnamefont {T.}~\bibnamefont {Hirose}},\ and\ \bibinfo {author} {\bibfnamefont {O.}~\bibnamefont {Morikawa}},\ }\href@noop {} {\bibinfo {title} {{Kerr quasinormal modes and excitation factors from complex scaling}}} (\bibinfo {year} {2026}{\natexlab{c}}),\ \Eprint {https://arxiv.org/abs/2612.19689} {arXiv:2612.19689 [gr-qc]} \BibitemShut {NoStop}%
\bibitem [{\citenamefont {Morikawa}\ and\ \citenamefont {Ogawa}(2025)}]{Morikawa:2025xjq}%
  \BibitemOpen
  \bibfield  {author} {\bibinfo {author} {\bibfnamefont {O.}~\bibnamefont {Morikawa}}\ and\ \bibinfo {author} {\bibfnamefont {S.}~\bibnamefont {Ogawa}},\ }\href {https://doi.org/10.1007/JHEP10(2025)049} {\bibfield  {journal} {\bibinfo  {journal} {JHEP}\ }\textbf {\bibinfo {volume} {10}},\ \bibinfo {pages} {049}},\ \Eprint {https://arxiv.org/abs/2505.02301} {arXiv:2505.02301 [hep-th]} \BibitemShut {NoStop}%
\bibitem [{\citenamefont {Morikawa}\ and\ \citenamefont {Ogawa}(2026)}]{Morikawa:2025vvs}%
  \BibitemOpen
  \bibfield  {author} {\bibinfo {author} {\bibfnamefont {O.}~\bibnamefont {Morikawa}}\ and\ \bibinfo {author} {\bibfnamefont {S.}~\bibnamefont {Ogawa}},\ }\href {https://doi.org/10.1088/1751-8121/ae7224} {\bibfield  {journal} {\bibinfo  {journal} {J. Phys. A: Math. Theor.}\ }\textbf {\bibinfo {volume} {59}},\ \bibinfo {pages} {225306} (\bibinfo {year} {2026})},\ \Eprint {https://arxiv.org/abs/2508.09211} {arXiv:2508.09211 [quant-ph]} \BibitemShut {NoStop}%
\bibitem [{\citenamefont {Morikawa}(2026)}]{Morikawa:2026nzp}%
  \BibitemOpen
  \bibfield  {author} {\bibinfo {author} {\bibfnamefont {O.}~\bibnamefont {Morikawa}},\ }\href@noop {} {\bibinfo {title} {{Two Languages for the Same Resonance: From Nuclear Decay to Black-Hole Ringdown}}} (\bibinfo {year} {2026}),\ \Eprint {https://arxiv.org/abs/2608.29806} {arXiv:2608.29806 [gr-qc]} \BibitemShut {NoStop}%
\bibitem [{\citenamefont {Morikawa}\ \emph {et~al.}(2026{\natexlab{b}})\citenamefont {Morikawa}, \citenamefont {Ogawa},\ and\ \citenamefont {Onoda}}]{Morikawa:2025inx}%
  \BibitemOpen
  \bibfield  {author} {\bibinfo {author} {\bibfnamefont {O.}~\bibnamefont {Morikawa}}, \bibinfo {author} {\bibfnamefont {S.}~\bibnamefont {Ogawa}},\ and\ \bibinfo {author} {\bibfnamefont {S.}~\bibnamefont {Onoda}},\ }\href {https://doi.org/10.1103/pf6y-lxzp} {\bibfield  {journal} {\bibinfo  {journal} {Phys. Rev. A}\ }\textbf {\bibinfo {volume} {113}},\ \bibinfo {pages} {052225} (\bibinfo {year} {2026}{\natexlab{b}})},\ \Eprint {https://arxiv.org/abs/2512.24528} {arXiv:2512.24528 [quant-ph]} \BibitemShut {NoStop}%
\bibitem [{SM()}]{SM}%
  \BibitemOpen
  \href@noop {} {}\bibinfo {note} {See Supplemental Material at [URL will be inserted by publisher] for the error analysis of the pair signal and of modal sums, numerical details and checks, and other response quantities, which includes Refs.~\cite{Davies:2003schur,Higham:2008functions,Higham:2010acta,AutoTortoise,Dormand:1980,Leaver:1985ax,Zerilli:1970se,Bezanson:2017}}\BibitemShut {NoStop}%
\bibitem [{\citenamefont {Davies}\ and\ \citenamefont {Higham}(2003)}]{Davies:2003schur}%
  \BibitemOpen
  \bibfield  {author} {\bibinfo {author} {\bibfnamefont {P.~I.}\ \bibnamefont {Davies}}\ and\ \bibinfo {author} {\bibfnamefont {N.~J.}\ \bibnamefont {Higham}},\ }\href {https://doi.org/10.1137/S0895479802410815} {\bibfield  {journal} {\bibinfo  {journal} {SIAM J. Matrix Anal. Appl.}\ }\textbf {\bibinfo {volume} {25}},\ \bibinfo {pages} {464} (\bibinfo {year} {2003})}\BibitemShut {NoStop}%
\bibitem [{\citenamefont {Higham}(2008)}]{Higham:2008functions}%
  \BibitemOpen
  \bibfield  {author} {\bibinfo {author} {\bibfnamefont {N.~J.}\ \bibnamefont {Higham}},\ }\href@noop {} {\emph {\bibinfo {title} {{Functions of Matrices: Theory and Computation}}}}\ (\bibinfo  {publisher} {SIAM},\ \bibinfo {address} {Philadelphia},\ \bibinfo {year} {2008})\BibitemShut {NoStop}%
\bibitem [{\citenamefont {Higham}\ and\ \citenamefont {Al-Mohy}(2010)}]{Higham:2010acta}%
  \BibitemOpen
  \bibfield  {author} {\bibinfo {author} {\bibfnamefont {N.~J.}\ \bibnamefont {Higham}}\ and\ \bibinfo {author} {\bibfnamefont {A.~H.}\ \bibnamefont {Al-Mohy}},\ }\href {https://doi.org/10.1017/S0962492910000036} {\bibfield  {journal} {\bibinfo  {journal} {Acta Numer.}\ }\textbf {\bibinfo {volume} {19}},\ \bibinfo {pages} {159} (\bibinfo {year} {2010})}\BibitemShut {NoStop}%
\bibitem [{\citenamefont {Morikawa}()}]{AutoTortoise}%
  \BibitemOpen
  \bibfield  {author} {\bibinfo {author} {\bibfnamefont {O.}~\bibnamefont {Morikawa}},\ }\href@noop {} {\bibinfo {title} {{AutoTortoise.jl}}},\ \bibinfo {howpublished} {\url{https://github.com/o-morikawa/AutoTortoise.jl}},\ \bibinfo {note} {version 0.1.4}\BibitemShut {NoStop}%
\bibitem [{\citenamefont {Dormand}\ and\ \citenamefont {Prince}(1980)}]{Dormand:1980}%
  \BibitemOpen
  \bibfield  {author} {\bibinfo {author} {\bibfnamefont {J.~R.}\ \bibnamefont {Dormand}}\ and\ \bibinfo {author} {\bibfnamefont {P.~J.}\ \bibnamefont {Prince}},\ }\href@noop {} {\bibfield  {journal} {\bibinfo  {journal} {J. Comput. Appl. Math.}\ }\textbf {\bibinfo {volume} {6}},\ \bibinfo {pages} {19} (\bibinfo {year} {1980})}\BibitemShut {NoStop}%
\bibitem [{\citenamefont {Leaver}(1985)}]{Leaver:1985ax}%
  \BibitemOpen
  \bibfield  {author} {\bibinfo {author} {\bibfnamefont {E.~W.}\ \bibnamefont {Leaver}},\ }\href@noop {} {\bibfield  {journal} {\bibinfo  {journal} {Proc. Roy. Soc. Lond. A}\ }\textbf {\bibinfo {volume} {402}},\ \bibinfo {pages} {285} (\bibinfo {year} {1985})}\BibitemShut {NoStop}%
\bibitem [{\citenamefont {Zerilli}(1970)}]{Zerilli:1970se}%
  \BibitemOpen
  \bibfield  {author} {\bibinfo {author} {\bibfnamefont {F.~J.}\ \bibnamefont {Zerilli}},\ }\href@noop {} {\bibfield  {journal} {\bibinfo  {journal} {Phys. Rev. Lett.}\ }\textbf {\bibinfo {volume} {24}},\ \bibinfo {pages} {737} (\bibinfo {year} {1970})}\BibitemShut {NoStop}%
\bibitem [{\citenamefont {Bezanson}\ \emph {et~al.}(2017)\citenamefont {Bezanson}, \citenamefont {Edelman}, \citenamefont {Karpinski},\ and\ \citenamefont {Shah}}]{Bezanson:2017}%
  \BibitemOpen
  \bibfield  {author} {\bibinfo {author} {\bibfnamefont {J.}~\bibnamefont {Bezanson}}, \bibinfo {author} {\bibfnamefont {A.}~\bibnamefont {Edelman}}, \bibinfo {author} {\bibfnamefont {S.}~\bibnamefont {Karpinski}},\ and\ \bibinfo {author} {\bibfnamefont {V.~B.}\ \bibnamefont {Shah}},\ }\href@noop {} {\bibfield  {journal} {\bibinfo  {journal} {SIAM Rev.}\ }\textbf {\bibinfo {volume} {59}},\ \bibinfo {pages} {65} (\bibinfo {year} {2017})}\BibitemShut {NoStop}%
\bibitem [{\citenamefont {Aguilar}\ and\ \citenamefont {Combes}(1971)}]{Aguilar:1971ve}%
  \BibitemOpen
  \bibfield  {author} {\bibinfo {author} {\bibfnamefont {J.}~\bibnamefont {Aguilar}}\ and\ \bibinfo {author} {\bibfnamefont {J.~M.}\ \bibnamefont {Combes}},\ }\href@noop {} {\bibfield  {journal} {\bibinfo  {journal} {Commun. Math. Phys.}\ }\textbf {\bibinfo {volume} {22}},\ \bibinfo {pages} {269} (\bibinfo {year} {1971})}\BibitemShut {NoStop}%
\bibitem [{\citenamefont {Balslev}\ and\ \citenamefont {Combes}(1971)}]{Balslev:1971vb}%
  \BibitemOpen
  \bibfield  {author} {\bibinfo {author} {\bibfnamefont {E.}~\bibnamefont {Balslev}}\ and\ \bibinfo {author} {\bibfnamefont {J.~M.}\ \bibnamefont {Combes}},\ }\href@noop {} {\bibfield  {journal} {\bibinfo  {journal} {Commun. Math. Phys.}\ }\textbf {\bibinfo {volume} {22}},\ \bibinfo {pages} {280} (\bibinfo {year} {1971})}\BibitemShut {NoStop}%
\bibitem [{\citenamefont {Simon}(1979)}]{Simon:1979ecs}%
  \BibitemOpen
  \bibfield  {author} {\bibinfo {author} {\bibfnamefont {B.}~\bibnamefont {Simon}},\ }\href@noop {} {\bibfield  {journal} {\bibinfo  {journal} {Phys. Lett. A}\ }\textbf {\bibinfo {volume} {71}},\ \bibinfo {pages} {211} (\bibinfo {year} {1979})}\BibitemShut {NoStop}%
\bibitem [{\citenamefont {Hashimoto}\ \emph {et~al.}(2015)\citenamefont {Hashimoto}, \citenamefont {Kanki}, \citenamefont {Hayakawa},\ and\ \citenamefont {Petrosky}}]{Hashimoto:2014ep}%
  \BibitemOpen
  \bibfield  {author} {\bibinfo {author} {\bibfnamefont {K.}~\bibnamefont {Hashimoto}}, \bibinfo {author} {\bibfnamefont {K.}~\bibnamefont {Kanki}}, \bibinfo {author} {\bibfnamefont {H.}~\bibnamefont {Hayakawa}},\ and\ \bibinfo {author} {\bibfnamefont {T.}~\bibnamefont {Petrosky}},\ }\href {https://doi.org/10.1093/ptep/ptu183} {\bibfield  {journal} {\bibinfo  {journal} {Prog. Theor. Exp. Phys.}\ }\textbf {\bibinfo {volume} {2015}},\ \bibinfo {pages} {023A02} (\bibinfo {year} {2015})},\ \Eprint {https://arxiv.org/abs/1409.7453} {arXiv:1409.7453 [quant-ph]} \BibitemShut {NoStop}%
\bibitem [{\citenamefont {Besson}\ and\ \citenamefont {Jaramillo}(2025)}]{Besson:2025keldysh}%
  \BibitemOpen
  \bibfield  {author} {\bibinfo {author} {\bibfnamefont {J.}~\bibnamefont {Besson}}\ and\ \bibinfo {author} {\bibfnamefont {J.~L.}\ \bibnamefont {Jaramillo}},\ }\href {https://doi.org/10.1007/s10714-025-03438-6} {\bibfield  {journal} {\bibinfo  {journal} {Gen. Rel. Grav.}\ }\textbf {\bibinfo {volume} {57}},\ \bibinfo {pages} {110} (\bibinfo {year} {2025})},\ \Eprint {https://arxiv.org/abs/2412.02793} {arXiv:2412.02793 [gr-qc]} \BibitemShut {NoStop}%
\bibitem [{\citenamefont {Linck}(2026)}]{Linck:2026uniform}%
  \BibitemOpen
  \bibfield  {author} {\bibinfo {author} {\bibfnamefont {P.}~\bibnamefont {Linck}},\ }\href@noop {} {\bibinfo {title} {{Uniformly convergent perturbation theory for open quantum systems at, near, and away from exceptional points}}} (\bibinfo {year} {2026}),\ \Eprint {https://arxiv.org/abs/2611.23604} {arXiv:2611.23604 [quant-ph]} \BibitemShut {NoStop}%
\bibitem [{\citenamefont {Sakurai}\ and\ \citenamefont {Sugiura}(2003)}]{Sakurai:2003}%
  \BibitemOpen
  \bibfield  {author} {\bibinfo {author} {\bibfnamefont {T.}~\bibnamefont {Sakurai}}\ and\ \bibinfo {author} {\bibfnamefont {H.}~\bibnamefont {Sugiura}},\ }\href@noop {} {\bibfield  {journal} {\bibinfo  {journal} {J. Comput. Appl. Math.}\ }\textbf {\bibinfo {volume} {159}},\ \bibinfo {pages} {119} (\bibinfo {year} {2003})}\BibitemShut {NoStop}%
\bibitem [{\citenamefont {Polizzi}(2009)}]{Polizzi:2009}%
  \BibitemOpen
  \bibfield  {author} {\bibinfo {author} {\bibfnamefont {E.}~\bibnamefont {Polizzi}},\ }\href@noop {} {\bibfield  {journal} {\bibinfo  {journal} {Phys. Rev. B}\ }\textbf {\bibinfo {volume} {79}},\ \bibinfo {pages} {115112} (\bibinfo {year} {2009})}\BibitemShut {NoStop}%
\bibitem [{\citenamefont {Beyn}(2012)}]{Beyn:2012}%
  \BibitemOpen
  \bibfield  {author} {\bibinfo {author} {\bibfnamefont {W.-J.}\ \bibnamefont {Beyn}},\ }\href@noop {} {\bibfield  {journal} {\bibinfo  {journal} {Linear Algebra Appl.}\ }\textbf {\bibinfo {volume} {436}},\ \bibinfo {pages} {3839} (\bibinfo {year} {2012})}\BibitemShut {NoStop}%
\bibitem [{\citenamefont {Binkowski}\ \emph {et~al.}(2024)\citenamefont {Binkowski}, \citenamefont {Kullig}, \citenamefont {Betz}, \citenamefont {Zschiedrich}, \citenamefont {Walther}, \citenamefont {Wiersig},\ and\ \citenamefont {Burger}}]{Binkowski:2024sensitivities}%
  \BibitemOpen
  \bibfield  {author} {\bibinfo {author} {\bibfnamefont {F.}~\bibnamefont {Binkowski}}, \bibinfo {author} {\bibfnamefont {J.}~\bibnamefont {Kullig}}, \bibinfo {author} {\bibfnamefont {F.}~\bibnamefont {Betz}}, \bibinfo {author} {\bibfnamefont {L.}~\bibnamefont {Zschiedrich}}, \bibinfo {author} {\bibfnamefont {A.}~\bibnamefont {Walther}}, \bibinfo {author} {\bibfnamefont {J.}~\bibnamefont {Wiersig}},\ and\ \bibinfo {author} {\bibfnamefont {S.}~\bibnamefont {Burger}},\ }\href {https://doi.org/10.1103/PhysRevResearch.6.023148} {\bibfield  {journal} {\bibinfo  {journal} {Phys. Rev. Res.}\ }\textbf {\bibinfo {volume} {6}},\ \bibinfo {pages} {023148} (\bibinfo {year} {2024})},\ \Eprint {https://arxiv.org/abs/2402.17648} {arXiv:2402.17648 [physics.comp-ph]} \BibitemShut {NoStop}%
\bibitem [{\citenamefont {Rescigno}\ and\ \citenamefont {McCurdy}(2000)}]{Rescigno:2000fedvr}%
  \BibitemOpen
  \bibfield  {author} {\bibinfo {author} {\bibfnamefont {T.~N.}\ \bibnamefont {Rescigno}}\ and\ \bibinfo {author} {\bibfnamefont {C.~W.}\ \bibnamefont {McCurdy}},\ }\href@noop {} {\bibfield  {journal} {\bibinfo  {journal} {Phys. Rev. A}\ }\textbf {\bibinfo {volume} {62}},\ \bibinfo {pages} {032706} (\bibinfo {year} {2000})}\BibitemShut {NoStop}%
\bibitem [{\citenamefont {Price}(1972)}]{Price:1972pw}%
  \BibitemOpen
  \bibfield  {author} {\bibinfo {author} {\bibfnamefont {R.~H.}\ \bibnamefont {Price}},\ }\href@noop {} {\bibfield  {journal} {\bibinfo  {journal} {Phys. Rev. D}\ }\textbf {\bibinfo {volume} {5}},\ \bibinfo {pages} {2419} (\bibinfo {year} {1972})}\BibitemShut {NoStop}%
\bibitem [{\citenamefont {Ching}\ \emph {et~al.}(1995)\citenamefont {Ching}, \citenamefont {Leung}, \citenamefont {Suen},\ and\ \citenamefont {Young}}]{Ching:1995tj}%
  \BibitemOpen
  \bibfield  {author} {\bibinfo {author} {\bibfnamefont {E.~S.~C.}\ \bibnamefont {Ching}}, \bibinfo {author} {\bibfnamefont {P.~T.}\ \bibnamefont {Leung}}, \bibinfo {author} {\bibfnamefont {W.~M.}\ \bibnamefont {Suen}},\ and\ \bibinfo {author} {\bibfnamefont {K.}~\bibnamefont {Young}},\ }\href@noop {} {\bibfield  {journal} {\bibinfo  {journal} {Phys. Rev. D}\ }\textbf {\bibinfo {volume} {52}},\ \bibinfo {pages} {2118} (\bibinfo {year} {1995})},\ \Eprint {https://arxiv.org/abs/gr-qc/9507035} {arXiv:gr-qc/9507035} \BibitemShut {NoStop}%
\end{thebibliography}%
